# Semi-supervised conditional generative learning for accurate and diverse aerodynamic shape design

**Long Ma [a,c,d], Xiaojing Wu [b,*], Weiwei Zhang [a,c,d]**

[a] *School of Aeronautics, Northwestern Polytechnical University, Xi’an 710072, China*

[b] *Institute of AI for Industries, Chinese Academy of Sciences, Nanjing 211135, China*

[c] *International Joint Institute of Artificial Intelligence on Fluid Mechanics, Northwestern Polytechnical University, Xi’an 710072, China;*

[d] *National Key Laboratory of Aircraft Configuration Design, Xi’an 710072, China*

[*] Corresponding author.

E-mail address: xjwu@iaii.ac.cn

**Abstract:**

In the field of aerodynamic design, conditional generative models have attracted increasing attention due to their potential to improve design efficiency and reduce reliance on design expertise. However, many existing models rely on costly labeled data, while the abundant and readily available unlabeled geometric data remains underutilized. This wastes data and limits the ability of models to capture geometric information. We propose a semi-supervised conditional variational autoencoder to exploit labeled and unlabeled data, with a focus on improving generation quality. Labeled data are used to learn the label distribution, while their geometric information is further exploited through a label-masking mechanism. A probabilistic label inference network with statistical prior constraints is constructed to estimate pseudo-labels for unlabeled data. The labeled and pseudo-labeled data are then jointly fed into a shared encoder-decoder architecture to enhance the learning of geometric features and conditional distributions. The proposed model is applied to airfoil aerodynamic design using XFOIL and Reynolds-averaged Navier-Stokes data to validate its effectiveness. The results demonstrate that our method outperforms existing state-of-the-art methods in conditions generation tasks involving aerodynamic performance, geometric constraints, and flow conditions. It achieves lower conditional generation errors while maintaining higher geometric diversity. These capabilities make the proposed method promising for practical aerodynamic design by providing diverse candidate shapes for design requirements.

**KEYWORDS:** Aerodynamic design; Conditional generative model; Semi-supervised learning; Variational autoencoder; Diversity

# 1. Introduction

Aerodynamic shape design plays an important role in the development of transportation equipment, affecting performance metrics such as safety and economic efficiency [1]. To obtain aerodynamic shapes that satisfy design requirements, forward and inverse design methods [2–5] have been widely developed. Typical forward methods include gradient-based optimization [6,7] and surrogate-based optimization [8], which iteratively search the design space and perform expensive simulations to approach optimal solutions. However, these methods often rely on existing baseline geometries, making it difficult to obtain diverse candidate shapes. Moreover，key decisions in the design process, such as the selection of optimization regions and deformation ranges, often rely heavily on expert experience, which may lead to prolonged design cycles.

With the development of deep learning, generative learning has emerged as a promising approach for inverse aerodynamic shape design [9,10]. By learning the probability distributions of data, generative models can directly produce new candidates according to design objectives. Typical generative models include variational autoencoder (VAE) [11], generative adversarial network (GAN) [12,13], and diffusion model [14]. But these methods lack mechanisms for incorporating aerodynamic information, making it difficult to control the aerodynamic performance of the generated shapes. Researchers have explored two approaches to address this issue: (1) incorporating physical information into the generative model, enabling the model to generate shapes and predict their aerodynamic performance. The generated samples are then evaluated and screened to identify shapes that meet the desired requirements; and (2) introducing aerodynamic performance labels as generation conditions, enabling the model to directly generate shapes with the target performance. Such methods are also referred to as conditional generative learning.

For approaches that incorporate physical information into generative models, Vatani et al. [15] embedded a vehicle drag-coefficient prediction network into the latent feature space of a VAE. By adjusting a subset of the encoder parameters based on predicted drag, they optimized vehicle shapes for drag reduction. You et al. [16] proposed a shape-and-physics variational autoencoder (SP-VAE) to learn geometric and aerodynamic performance in a shared latent space. By incorporating performance constraints into the shape generation process, the model generates three-dimensional shapes that satisfy both geometric plausibility and physical performance requirements. However, these methods still require iterative trial and error to obtain shapes that meet the target performance. Conditional generative learning can alleviate this limitation. Wang et al. [17] and Yonekura et al. [18] developed a conditional variational autoencoder (CVAE) and a $\mathcal{S}$-CVAE based on von Mises–Fischer distribution, respectively, enabling the direct generation of airfoils with specified aerodynamic performance. Zhao et al. [19] proposed a continuous conditional diffusion probabilistic model (CcDPM), which introduces multipoint design conditions at different diffusion time steps to guide the generation process. The model can generate rocket configurations that satisfy multiple target performance requirements. Additionally, to improve the reliability of the generated results, Wada et al. [20] developed a physics-guided cGAN framework. An external physics solver is introduced to constrain the generation process, reducing the discrepancy between the generated results and the target performance. However, training such models typically requires tens of thousands of aerodynamic samples to ensure sufficient generative capability [19]. Since aerodynamic data are expensive to obtain through simulations or experiments, it is difficult to balance the modeling cost and model capability.

Overall, existing conditional generative design methods still face two major challenges: (1) Their training relies on labeled data. But high-fidelity aerodynamic labels typically require costly numerical simulations or experiment [21,22], leading to high modeling costs. Meanwhile, unlabeled data remain underutilized, limiting the learning of the rich geometric information. In aerodynamic design, unlabeled shape data can be obtained at low cost through geometric parameterization or other approaches [23,24]. The rich geometric information has the potential to help the model better capture the shape features and explore a broader design space. (2) The accuracy and diversity of the generated results are difficult to ensure. On the one hand, the actual performance of generated results may deviate from the target performance. On the other hand, generated results that satisfy the target conditions may lack sufficient geometric diversity, making it difficult to provide a diverse set of candidate designs for tasks with different requirements. These factors limit the engineering applicability of conditional generative design.

Semi-supervised generative learning, which integrates labeled and unlabeled data, provides a promising approach to alleviating these challenges. By leveraging abundant and readily available unlabeled geometries, the model can better learn the geometric distribution, thereby improving its generative capability. Kingma et al. [25] proposed a semi-supervised learning framework based on VAE, which jointly learns the data distributions from labeled and unlabeled data. Kumar et al. [26] proposed a semi-supervised generative adversarial network (SS-GAN). The framework separately learns the marginal and conditional distributions of the data and achieves improved image learning performance. Zhang et al. [27] proposed an adversarial variational embedding model (AVAE) that combines VAE with semi-supervised GANs. By introducing adversarial training into the latent space of the VAE, the model achieves improved performance in classification tasks. These studies demonstrate the potential of semi-supervised generative models to improve model performance. However, based on our review of the existing literature, applications of semi-supervised generative learning to engineering problems such as aerodynamic design, where labels are continuous and strongly nonlinear, remain limited. Existing studies have mainly focused on tasks such as image learning and classification with discrete labels.

Therefore, we propose a semi-supervised conditional variational autoencoder (SSCVAE) for aerodynamic shape design to improve conditional generation with limited labeled data. The two types of data are jointly utilized within a unified variational learning framework. Labeled data are used to train a probabilistic label inference network to predict pseudo-labels for unlabeled data. The statistical distribution of the labels is used as a prior constraint on the predicted means and variances. A label masking mechanism is introduced to enhance geometric feature learning from labeled data. The unlabeled data with their predicted pseudo-labels and the labeled data are fed into a shared encoder–decoder architecture for conditional generation and geometric reconstruction. This enables the model to learn richer geometric information, thereby improving its generation quality. Using airfoil design as examples, we evaluate the proposed method using XFOIL [28] and Reynolds-averaged Navier–Stokes (RANS) [29] data. The evaluation considers conditional generation based on aerodynamic performance, geometry-constrained conditional generation, and conditional generation under complex flow conditions. The results show that the proposed method achieves higher conditional generation accuracy and geometric diversity than existing state-of-the-art methods across different tasks.

The remainder of this paper is organized as follows. Section 2 provides a detailed description of the proposed method. Section 3 introduces the evaluation methods for generation accuracy and diversity, and compares the performance of different generative models using real airfoil cases. We conclude our work in Section 4.

## 2. Semi-supervised conditional generative modeling

### *2.1 Variational autoencoder*

VAE is a generative probabilistic model based on variational inference, which learns the latent distribution to generate new data. The core idea of VAE is to assume that the observed variable $\boldsymbol{x}$ is generated from a latent variable $\boldsymbol{z}$. In this study, $\boldsymbol{x}$ represents the geometric representation of an aerodynamic shape. The encoder $q_{\phi}(\boldsymbol{z}|\boldsymbol{x})$ is introduced to approximate the true posterior distribution $p_{\theta}(\boldsymbol{z}|\boldsymbol{x})$, while the decoder $p_{\theta}(\boldsymbol{x}|\boldsymbol{z})$ models the conditional distribution of $\boldsymbol{x}$ given $\boldsymbol{z}$. For a given sample $\boldsymbol{x}$, its marginal log-likelihood can be expressed as

$$logp_{\theta}(\boldsymbol{x}) = log \int p_{\theta}(\boldsymbol{x}|\boldsymbol{z}) \, p_{\theta}(\boldsymbol{z}) d\boldsymbol{z} \tag{1}$$

where $p_{\theta}(\boldsymbol{z})$ is the prior distribution of the latent variable. However, this integral is intractable. By introducing the encoder to approximate the posterior distribution, Eq. (1) can be rewritten as

$$logp_{\theta}(\boldsymbol{x}) = log \int \frac{p_{\theta}(\boldsymbol{x}|\boldsymbol{z}) p_{\theta}(\boldsymbol{z})}{q_{\phi}(\boldsymbol{z}|\boldsymbol{x})} q_{\phi}(\boldsymbol{z}|\boldsymbol{x}) d\boldsymbol{z} \tag{2}$$

According to Jensen’s inequality [30], the evidence lower bound (ELBO) can be obtained as

$$logp_{\theta}(\boldsymbol{x}) \geq \mathbb{E}_{z \sim q_{\phi}(\boldsymbol{z}|\boldsymbol{x})}[logp_{\theta}(\boldsymbol{x}|\boldsymbol{z})] - D_{KL}(q_{\phi}(\boldsymbol{z}|\boldsymbol{x})||p_{\theta}(\boldsymbol{z})) \tag{3}$$

where $D_{KL}$ is the Kullback-Leibler (KL) divergence [31]. By maximizing the evidence lower bound to optimize the model parameters $\phi$ and $\theta$, the optimization objective function can be defined as:

$$\mathcal{L}_{VAE}(\phi, \theta; \boldsymbol{x}) = \mathbb{E}_{\boldsymbol{z} \sim q_{\phi}(\boldsymbol{z}|\boldsymbol{x})}[logp_{\theta}(\boldsymbol{x}|\boldsymbol{z})] - D_{KL}(q_{\phi}(\boldsymbol{z}|\boldsymbol{x})||p_{\theta}(\boldsymbol{z})) \tag{4}$$

However, VAE learns the data distribution without incorporating condition information, making it difficult to generate shapes with target attributes, such as aerodynamic performance or geometric characteristics. CVAE introduces a condition variable $\boldsymbol{c}$ into both the encoder and decoder to learn the conditional distribution $p_{\theta}(\boldsymbol{x}|\boldsymbol{c})$, enabling the generation of shapes with target attributes. The corresponding ELBO can be expressed as

$$logp_{\theta}(\boldsymbol{x}|\boldsymbol{c}) \geq \mathbb{E}_{z \sim q_{\phi}(\boldsymbol{z}|\boldsymbol{x}, \boldsymbol{c})}[logp_{\theta}(\boldsymbol{x}|\boldsymbol{z}, \boldsymbol{c})] - D_{KL}(q_{\phi}(\boldsymbol{z}|\boldsymbol{x}, \boldsymbol{c})||p_{\theta}(\boldsymbol{z}|\boldsymbol{c})) \tag{5}$$

## *2.2 Semi-supervised conditional variational autoencoder*

CVAE training relies on labeled data to achieve high-quality generation. However, such data are often costly to acquire. Limited labeled data may provide insufficient coverage of the geometric design space. In contrast, abundant unlabeled geometric data can be readily obtained through parametric or generative methods. Therefore, we develop a SSCVAE architecture to exploit the complementary information from labeled and unlabeled data. The dataset is divided into a labeled dataset $\boldsymbol{\mathcal{D}_L} = \left\{(\boldsymbol{x}^{(i)}, \boldsymbol{c}^{(i)})\right\}_{i=1}^{\boldsymbol{N_L}}$ and an unlabeled dataset $\boldsymbol{\mathcal{D}_U} = \left\{(\boldsymbol{x}^{(j)})\right\}_{j=1}^{\boldsymbol{N_U}}$. For $\boldsymbol{\mathcal{D}_L}$, the learning objective of the model is to maximize the log-likelihood of the joint distribution

$$\max_{\theta} \sum_{(\boldsymbol{x},\boldsymbol{c})\in\boldsymbol{\mathcal{D}_L}} logp_\theta(\boldsymbol{x}, \boldsymbol{c}) \tag{6}$$

The generation process is assumed to sample from the prior distribution $p_\theta(\boldsymbol{z})$, which is assumed to follow a standard normal distribution, $\boldsymbol{z} \sim \mathcal{N}(0, \boldsymbol{I})$, in this study. Given the condition $\boldsymbol{c}$, the observed data $\boldsymbol{x}$ are generated by sampling the latent variable $\boldsymbol{z}$. A condition-independent prior is adopted for the latent variable $\boldsymbol{z}$ [32]. the joint distribution can be expressed as

$$p_\theta(\boldsymbol{x}, \boldsymbol{c}, \boldsymbol{z}) = p_\theta(\boldsymbol{x}|\boldsymbol{c}, \boldsymbol{z})p_\theta(\boldsymbol{c})p_\theta(\boldsymbol{z}) \tag{7}$$

The marginal log-likelihood is

$$logp_\theta(\boldsymbol{x}, \boldsymbol{c}) = log \int p_\theta(\boldsymbol{x}, \boldsymbol{c}, \boldsymbol{z})\, d\boldsymbol{z} \tag{8}$$

Since the marginal log-likelihood is intractable, the variational posterior distribution $q_\phi(\boldsymbol{z}|\boldsymbol{x}, \boldsymbol{c})$ approximated by the encoder is introduced to rewrite it as

$$logp_\theta(\boldsymbol{x}, \boldsymbol{c}) = log \int q_\phi(\boldsymbol{z}|\boldsymbol{x}, \boldsymbol{c}) \frac{p_\theta(\boldsymbol{x}, \boldsymbol{c}, \boldsymbol{z})}{q_\phi(\boldsymbol{z}|\boldsymbol{x}, \boldsymbol{c})} d\boldsymbol{z} \tag{9}$$

According to Jensen's inequality [30], the ELBO can be obtained as

$$\begin{aligned} logp_\theta(\boldsymbol{x}, \boldsymbol{c}) &\geq \mathbb{E}_{\boldsymbol{z}\sim q_\phi(\boldsymbol{z}|\boldsymbol{x}, \boldsymbol{c})} \left[ log \frac{p_\theta(\boldsymbol{x}|\boldsymbol{c}, \boldsymbol{z})p_\theta(\boldsymbol{c})p_\theta(\boldsymbol{z})}{q_\phi(\boldsymbol{z}|\boldsymbol{x}, \boldsymbol{c})} \right] \\ &= \mathbb{E}_{\boldsymbol{z}\sim q_\phi(\boldsymbol{z}|\boldsymbol{x}, \boldsymbol{c})}[logp_\theta(\boldsymbol{x}|\boldsymbol{c}, \boldsymbol{z})] - D_{KL}(q_\phi(\boldsymbol{z}|\boldsymbol{x}, \boldsymbol{c})||p_\theta(\boldsymbol{z})) \\ &\quad + E_{\boldsymbol{z}\sim q_\phi(\boldsymbol{z}|\boldsymbol{x}, \boldsymbol{c})}[logp_\theta(\boldsymbol{c})] \end{aligned} \tag{10}$$

Since $logp_\theta(\boldsymbol{c})$ is independent of $\boldsymbol{z}$, $E_{\boldsymbol{z}\sim q_\phi(\boldsymbol{z}|\boldsymbol{x}, \boldsymbol{c})}[logp_\theta(\boldsymbol{c})] = logp_\theta(\boldsymbol{c})$. The

objective function for learning from labeled data can be written as

$$\max_{\theta,\phi} \mathcal{L}_L(\phi, \theta; \boldsymbol{x}, \boldsymbol{c}) \tag{11}$$

$$\begin{aligned} \mathcal{L}_L(\phi, \theta; \boldsymbol{x}, \boldsymbol{c}) = {} & \mathbb{E}_{\boldsymbol{z} \sim q_\phi(\boldsymbol{z}|\boldsymbol{x}, \boldsymbol{c})}[log p_\theta(\boldsymbol{x}|\boldsymbol{c}, \boldsymbol{z})] - D_{KL}(q_\phi(\boldsymbol{z}|\boldsymbol{x}, \boldsymbol{c}) || p_\theta(\boldsymbol{z})) \\ & + log p_\theta(\boldsymbol{c}) \end{aligned} \tag{12}$$

For $\boldsymbol{\mathcal{D}}_{\boldsymbol{U}}$, since the performance labels are unavailable for the samples, the missing label $\boldsymbol{c}$ and the latent variable $\boldsymbol{z}$ are jointly treated as latent variables. The objective is to maximize the marginal log-likelihood:

$$\max_{\theta} \sum_{(\boldsymbol{x}) \in \boldsymbol{\mathcal{D}}_{\boldsymbol{U}}} log p_\theta(\boldsymbol{x}) \tag{13}$$

$$log p_\theta(\boldsymbol{x}) = log \iint p_\theta(\boldsymbol{x}, \boldsymbol{c}, \boldsymbol{z}) d\boldsymbol{c} d\boldsymbol{z} \tag{14}$$

The joint variational posterior distribution $q_\phi(\boldsymbol{c}, \boldsymbol{z}|\boldsymbol{x})$ is introduced to evaluate this integral, and applying Jensen's inequality yields

$$\begin{aligned} log p_\theta(\boldsymbol{x}) & = log \iint q_\phi(\boldsymbol{c}, \boldsymbol{z}|\boldsymbol{x}) \frac{p_\theta(\boldsymbol{x}, \boldsymbol{c}, \boldsymbol{z})}{q_\phi(\boldsymbol{c}, \boldsymbol{z}|\boldsymbol{x})} d\boldsymbol{c} d\boldsymbol{z} \\ & \geq \mathbb{E}_{\boldsymbol{z} \sim q_\phi(\boldsymbol{c}, \boldsymbol{z}|\boldsymbol{x})} \left[ log \frac{p_\theta(\boldsymbol{x}|\boldsymbol{c}, \boldsymbol{z}) p_\theta(\boldsymbol{c}) p_\theta(\boldsymbol{z})}{q_\phi(\boldsymbol{c}, \boldsymbol{z}|\boldsymbol{x})} \right] \end{aligned} \tag{15}$$

where the joint variational posterior $q_\phi(\boldsymbol{c}, \boldsymbol{z}|\boldsymbol{x})$ can be factorized into $q_\phi(\boldsymbol{c}|\boldsymbol{x})$ and $q_\phi(\boldsymbol{z}|\boldsymbol{x}, \boldsymbol{c})$. The objective function of the model for learning from the unlabeled data is

$$\begin{aligned} \mathcal{L}_U(\phi, \theta; \boldsymbol{x}) = {} & \mathbb{E}_{\boldsymbol{z} \sim q_\phi(\boldsymbol{c}, \boldsymbol{z}|\boldsymbol{x})} \big[ log p_\theta(\boldsymbol{x}|\boldsymbol{c}, \boldsymbol{z}) + log p_\theta(\boldsymbol{c}) + log p_\theta(\boldsymbol{z}) \\ & - log q_\phi(\boldsymbol{c}|\boldsymbol{x}) - log q_\phi(\boldsymbol{z}|\boldsymbol{x}, \boldsymbol{c}) \big] \end{aligned} \tag{16}$$

Thus, the following can be obtained:

$$\begin{aligned} \mathcal{L}_U(\phi, \theta; \boldsymbol{x}) = {} & \mathbb{E}_{\boldsymbol{c} \sim q_\phi(\boldsymbol{c}|\boldsymbol{x})} \Bigg[ \mathbb{E}_{\boldsymbol{z} \sim q_\phi(\boldsymbol{z}|\boldsymbol{x}, \boldsymbol{c})}[log p_\theta(\boldsymbol{x}|\boldsymbol{c}, \boldsymbol{z})] \\ & - D_{KL}(q_\phi(\boldsymbol{z}|\boldsymbol{x}, \boldsymbol{c}) || p_\theta(\boldsymbol{z})) + \mathbb{E}_{\boldsymbol{z} \sim q_\phi(\boldsymbol{c}|\boldsymbol{x})} \left[ log \frac{p_\theta(\boldsymbol{c})}{q_\phi(\boldsymbol{c}|\boldsymbol{x})} \right] \Bigg] \\ = {} & \mathbb{E}_{\boldsymbol{c} \sim q_\phi(\boldsymbol{c}|\boldsymbol{x})} \Big[ \mathbb{E}_{z \sim q_\phi(\boldsymbol{z}|\boldsymbol{x}, \boldsymbol{c})}[log p_\theta(\boldsymbol{x}|\boldsymbol{c}, \boldsymbol{z})] \\ & - D_{KL}(q_\phi(\boldsymbol{z}|\boldsymbol{x}, \boldsymbol{c}) || p_\theta(\boldsymbol{z})) \Big] - D_{KL}(q_\phi(\boldsymbol{c}|\boldsymbol{x}) || p_\theta(\boldsymbol{c})) \end{aligned} \tag{17}$$

To obtain accurate pseudo-labels for unlabeled data, we introduce a supervised term $\mathcal{L}_{sup}$ into the variational lower bound $\mathcal{L}_L(\phi, \theta; \boldsymbol{x}, \boldsymbol{c})$. The term maximizes the log-likelihood of the observed labels $\boldsymbol{c}$ under the label inference distribution $\log q_\phi(\boldsymbol{c}|\boldsymbol{x})$. This enables the network to learn the mapping from geometry to aerodynamic labels. It is defined as

$$\mathcal{L}_{sup} = \mathbb{E}_{\widetilde{p_l}(\boldsymbol{x},\boldsymbol{c})}\left[\log q_\phi(\boldsymbol{c}|\boldsymbol{x})\right] \tag{18}$$

where $\widetilde{p_l}(\boldsymbol{x}, \boldsymbol{c})$ the empirical distribution of the labeled data. We also introduce a label masking mechanism to improve the geometric representation capability of the model. By masking the label information, the labeled dataset $\boldsymbol{\mathcal{D}_L}$ participates in the geometric reconstruction training using only geometric information. It is defined as

$$\mathcal{L}_{mask}(\phi, \theta; \boldsymbol{x}) = \mathbb{E}_{\boldsymbol{c} \sim q_\phi(\boldsymbol{c}|\boldsymbol{x})}\left[\mathbb{E}_{z \sim q_\phi(\boldsymbol{z}|\boldsymbol{x},\boldsymbol{c})}[log p_\theta(\boldsymbol{x}|\boldsymbol{c}, \boldsymbol{z})]\right] \tag{19}$$

The overall optimization objective of the SSCVAE can be formulated by combining the above terms as

$$\max_{\theta,\phi} \mathcal{L} = \mathcal{L}_L(\phi, \theta; \boldsymbol{x}, \boldsymbol{c}) + \mathcal{L}_U(\phi, \theta; \boldsymbol{x}) + \mathcal{L}_{mask}(\phi, \theta; \boldsymbol{x}) + \mathcal{L}_{sup} \tag{20}$$

In practice, weighting coefficients $\alpha_{sup}$, $\beta$, $\alpha_{pri}$ are introduced to balance the different optimization objectives and improve the training performance. The final optimization objective of the SSCVAE is

$$\max_{\theta,\phi} \mathcal{L} = \mathcal{L}_L(\phi, \theta; \boldsymbol{x}, \boldsymbol{c}) + \mathcal{L}_U(\phi, \theta; \boldsymbol{x}) + \mathcal{L}_{mask}(\phi, \theta; \boldsymbol{x}) + \alpha_{sup} \cdot \mathcal{L}_{sup} \tag{21}$$

$$\begin{aligned}
\mathcal{L}_U(\phi, \theta; \boldsymbol{x}) = {} & \mathbb{E}_{\boldsymbol{c} \sim q_\phi(\boldsymbol{c}|\boldsymbol{x})}\Big[\mathbb{E}_{z \sim q_\phi(\boldsymbol{z}|\boldsymbol{x},\boldsymbol{c})}[log p_\theta(\boldsymbol{x}|\boldsymbol{c}, \boldsymbol{z})] - \beta \\
& \cdot D_{KL}(q_\phi(\boldsymbol{z}|\boldsymbol{x}, \boldsymbol{c})||p_\theta(\boldsymbol{z}))\Big] - \alpha_{pri} \cdot D_{KL}(q_\phi(\boldsymbol{c}|\boldsymbol{x})||p_\theta(\boldsymbol{c}))
\end{aligned} \tag{22}$$

$$\begin{aligned}
\mathcal{L}_L(\phi, \theta; \boldsymbol{x}, \boldsymbol{c}) = {} & \mathbb{E}_{\boldsymbol{z} \sim q_\phi(\boldsymbol{z}|\boldsymbol{x},\boldsymbol{c})}[log p_\theta(\boldsymbol{x}|\boldsymbol{c}, \boldsymbol{z})] - \beta \cdot D_{KL}(q_\phi(\boldsymbol{z}|\boldsymbol{x}, \boldsymbol{c})||p_\theta(\boldsymbol{z})) \\
& + log p_\theta(\boldsymbol{c})
\end{aligned} \tag{23}$$

The SSCVAE architecture derived from the above formulation is shown in Fig. 1. It mainly consists of a label inference network and shared encoder–decoder networks. For labeled samples, a supervised loss is defined according to Eq. (18) to train the label inference network, enabling it to learn the mapping from shape to aerodynamic performance. The label inference network takes the shape as input and outputs the mean and variance of the aerodynamic label distribution. Unlabeled samples are processed according to Eq. (22). The label inference network predicts the mean and variance of the aerodynamic performance for the unlabeled shapes. The mean is used as a pseudo-label for conditional generation learning. The prior loss is introduced to improve the plausibility of the predicted labels, while the variance is used to construct an entropy regularization term to optimize the label inference distribution. A label masking mechanism is introduced to improve data utilization. Labeled samples participate in geometric reconstruction without using label information to enhance the learning of geometric features. Finally, all data are jointly modeled through the shared encoder and decoder for geometric feature extraction, reconstruction, and conditional generation. Algorithm 1 summarizes the full algorithm description of the SSCVAE. The generation procedure is presented in Algorithm 2.

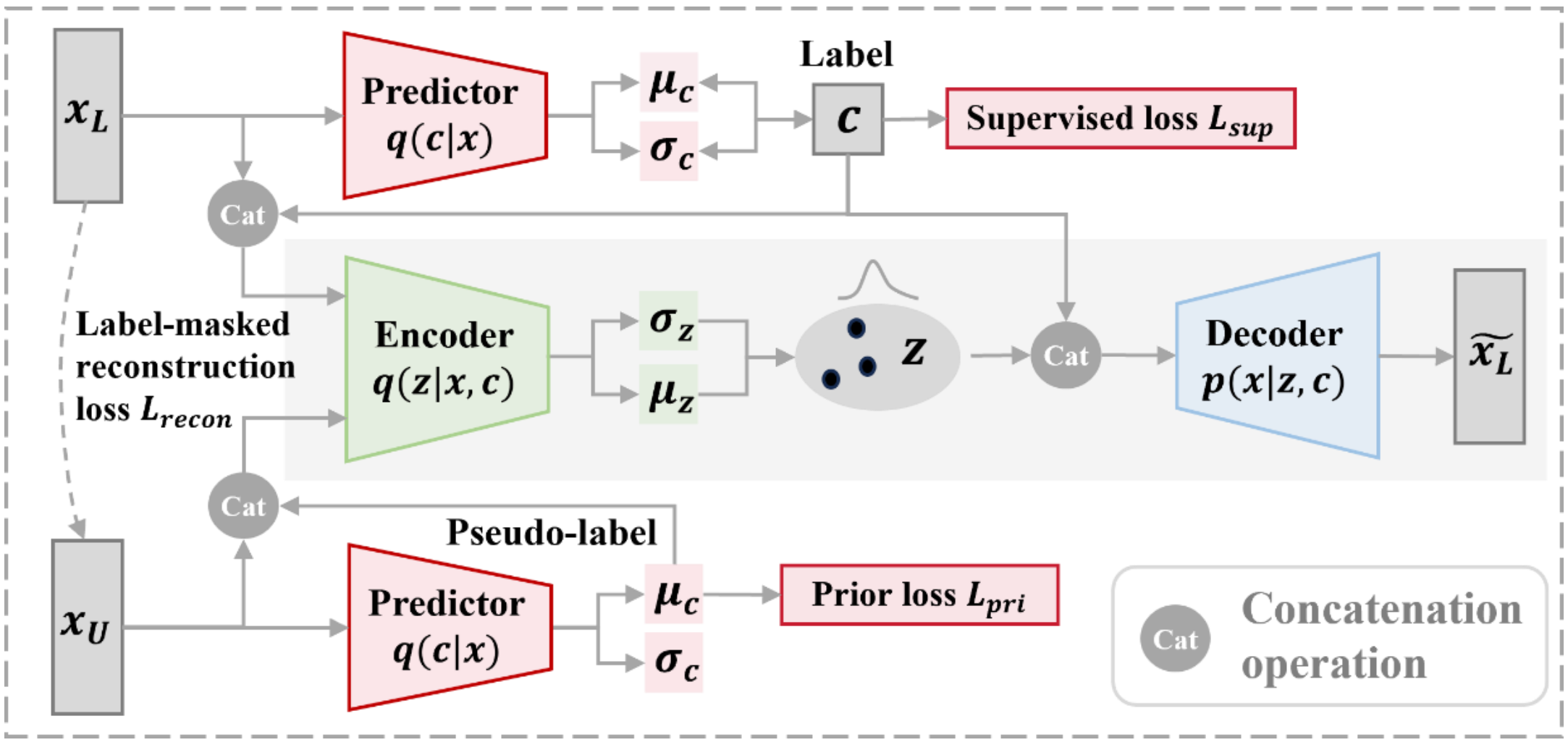

Fig. 1 Architecture of the SSCVAE

**Algorithm 1: Training of the proposed SSCVAE**

**Input:** Labeled dataset $\boldsymbol{\mathcal{D}}_{\boldsymbol{L}}\{(\boldsymbol{x_l}, \boldsymbol{c_l})\}$, unlabeled dataset $\boldsymbol{\mathcal{D}}_{\boldsymbol{U}}\{(\boldsymbol{x_u})\}$, hyperparameters $\alpha_{sup}, \beta, \alpha_{pri}$.

Initialize network parameters $\theta, \phi$.<br>
**while** not converged **do**<br>
Sample batch $(\boldsymbol{x_l}, \boldsymbol{c_l}) \sim \boldsymbol{\mathcal{D}}_{\boldsymbol{L}}$<br>
Sample batch $(\boldsymbol{x_u}) \sim \boldsymbol{\mathcal{D}}_{\boldsymbol{U}}$<br>
**Phase1:** Labeled branch:<br>
Encode $\boldsymbol{z_l} \sim q_\phi(\boldsymbol{z}|\boldsymbol{x_l}, \boldsymbol{c_l})$<br>
Compute reconstruction:<br>
$logp_\theta(\boldsymbol{x_l}|\boldsymbol{c_l}, \boldsymbol{z_l})$<br>
Compute KL term<br>
$KL_{zl} = D_{KL}(q_\phi(\boldsymbol{z}|\boldsymbol{x_l}, \boldsymbol{c_l})||p_\theta(\boldsymbol{z}))$<br>
$\mathcal{L}_L = \mathbb{E}[logp_\theta(\boldsymbol{x_l}|\boldsymbol{c_l}, \boldsymbol{z_l})] - \beta \cdot KL_l + logp_\theta(\boldsymbol{c_l})$<br>
**Phase2:** Supervised term:

$\mathcal{L}_{sup} = \mathbb{E}[\log q_{\phi}(\boldsymbol{c_l}|\boldsymbol{x_l})]$

**Phase3:** Unlabeled branch:

Predict pseudo-label:

$\boldsymbol{c_u} \sim q_{\phi}(\boldsymbol{c}|\boldsymbol{x_u})$

Encode latent:

$\boldsymbol{z_u} \sim q_{\phi}(\boldsymbol{z}|\boldsymbol{x_u}, \boldsymbol{c_u})$

Compute reconstruction:

$logp_{\theta}(\boldsymbol{x_u}|\boldsymbol{c_u}, \boldsymbol{z_u})$

Compute KL term:

$KL_{zu} = D_{KL}(q_{\phi}(\boldsymbol{z}|\boldsymbol{x_u}, \boldsymbol{c_u})||p_{\theta}(\boldsymbol{z}))$

$KL_{cu} = D_{KL}(q_{\phi}(\boldsymbol{c}|\boldsymbol{x_u})||p_{\theta}(\boldsymbol{c}))$

$\mathcal{L}_{U} = \mathbb{E}[logp_{\theta}(\boldsymbol{x_u}|\boldsymbol{c_u}, \boldsymbol{z_u})] - \beta \cdot KL_{zu} + \alpha_{pri} \cdot KL_{cu}$

**Phase4:** Masked labeled branch:

Drop label $\boldsymbol{c_l}$

Predict pseudo-label:

$\widehat{\boldsymbol{c_l}} \sim q_{\phi}(\boldsymbol{c}|\boldsymbol{x_l})$

Encode latent:

$\widehat{\boldsymbol{z_l}} \sim q_{\phi}(\boldsymbol{z}|\boldsymbol{x_l}, \widehat{\boldsymbol{c_l}})$

Compute reconstruction:

$logp_{\theta}(\boldsymbol{x_l}|\widehat{\boldsymbol{c_l}}, \widehat{\boldsymbol{z_l}})$

$\mathcal{L}_{mask} = \mathbb{E}[logp_{\theta}(\boldsymbol{x_l}|\widehat{\boldsymbol{c_l}}, \widehat{\boldsymbol{z_l}})]$

**Phase4:** Total objective:

$\mathcal{L} = \mathcal{L}_{L} + \alpha_{sup} \cdot \mathcal{L}_{sup} + \mathcal{L}_{U} + \mathcal{L}_{mask}$

Update $\theta, \varphi$ using $\nabla(\mathcal{L})$

**end while**

**Output:** Trained network parameters $\theta, \varphi$.

## Algorithm 2: Conditional generation

**Input:** Target condition $\boldsymbol{c}$, trained parameters $\theta$.

Estimate latent distribution from training data:

$\mu_z, \sigma_z \leftarrow$ statistics of encoded latent variables

Sample latent variable:

$\boldsymbol{z} \sim \mathcal{N}(\mu_z, \sigma_z^2)$

Generate geometry:

$\boldsymbol{x} \sim p_{\theta}(\boldsymbol{x}|\boldsymbol{z}, \boldsymbol{c})$

**Output:** Generated sample $\boldsymbol{x}$.

# 3. Validation and discussion

We validates the effectiveness of the proposed method using airfoil datasets obtained from XFOIL [28] and RANS simulations. XFOIL uses a panel method to solve the flow around airfoils. It is suitable for aerodynamic analysis of airfoils at subsonic speeds and small angles of attack. Its low computational cost but limited accuracy make it suitable for preliminary validation of the proposed method. RANS simulation can provide high-fidelity results of complex flow fields. However, they involve procedures such as mesh generation and numerical solution, resulting in higher computational costs.

For a fair comparison, the proposed SSCVAE and the baseline models (CVAE [17,32], $\mathcal{S}$-CVAE [18], cWGAN [33], cWGAN-gp [34,35]) all use multilayer perceptrons. Each subnetwork consists of five hidden layers, with 64 neurons in each layer. The learning rate, weight decay, and batch size are set to $5 \times 10^{-3}$, $5 \times 10^{-4}$, 256, respectively. For SSCVAE, the latent dimension and weighting coefficient $\beta$ are searched over $\{5, 10, 20\}$ and $\{0.01, 0.1\}$, respectively. The coefficients $\alpha_{sup}$ and $\alpha_{pri}$ are searched over $\{0.3, 0.4, 0.5\}$ and $\{0, 10^{-5}, 10^{-2}\}$, respectively.

The Coefficient of determination ($R^2$), mean absolute error (MAE), root mean squared error (RMSE) are used to evaluate the accuracy of conditional generation [36]. The geometric diversity is quantified as the average pairwise Euclidean distance $D_{geo}$ among generated samples, defined as

$$
\begin{gathered}
R^2 = 1 - \frac{\sum_{i=1}^{n} \left( c_i^{target} - c_i^{gen} \right)^2}{\sum_{i=1}^{n} \left( c_i^{target} - \bar{c} \right)^2} \\
\mathrm{MAE} = \frac{1}{n} \sum_{i=1}^{n} \left| c_i^{target} - c_i^{gen} \right| \\
\mathrm{RMSE} = \sqrt{\frac{1}{n} \sum_{i=1}^{n} \left( c_i^{target} - c_i^{gen} \right)^2} \\
D_{geo} = \frac{2}{n(n-1)} \sum_{i<j} \left\| \boldsymbol{x}_i - \boldsymbol{x}_j \right\|_2
\end{gathered}
\tag{24}
$$

where $c_i^{target}$ is the $i-th$ generation condition, $c_i^{gen}$ is the actual value obtained by evaluating the generation result under the $i-th$ condition. $n$ is the total number of conditions, $\bar{c} = \frac{1}{n} \sum_{i=1}^{n} c_i^{target}$ is the mean of all target conditions. $\boldsymbol{x}_i$ denotes the vector of thickness direction coordinates of the $i-th$ airfoil at the unified sampling points. A larger $D_{\text{geo}}$ indicates greater geometric differences among the generated shapes and higher geometric diversity.

### *3.1 XFOIL-based airfoil aerodynamic generation*

We construct a diverse airfoil dataset based on the UIUC airfoil database [37], which contains approximately 1600 airfoils. Following the preprocessing procedure in Ref. [38], non-smooth or abnormal airfoils are removed, leaving approximately 1400 airfoils. The trailing edges of all airfoils are closed, and each airfoil is uniformly discretized into 101 coordinate points, with variations only in the thickness direction. Based on the preprocessed database, a VAE is trained using the airfoil geometries to augment the database. New airfoils are then generated by sampling from the latent space and decoding the sampled latent variables. The generated airfoils are also checked for physical plausibility.

XFOIL is used to calculate the lift-to-drag ratio ($L/D$) of the airfoils at Reynolds number $Re = 10^6$ and angle of attack $\alpha = 0^\circ$. The $L/D$ values are used as condition labels for conditional generative modeling. Samples with negative lift coefficients or failed convergence are removed and regenerated. Fig. 2(a) shows the distributions of maximum thickness and maximum camber for the generated airfoils of VAE and those in the UIUC database. Except for a few zero-camber airfoils that are difficult to generate, the generated airfoils cover and extend the geometric distribution of the original database. The corresponding distributions of the lift coefficient ($Cl$) and drag coefficient ($Cd$) are shown in Fig. 2(b). The generated airfoils also cover and extend the aerodynamic performance range of the original database. These indicate that the generated samples exhibit good geometric and aerodynamic diversity.

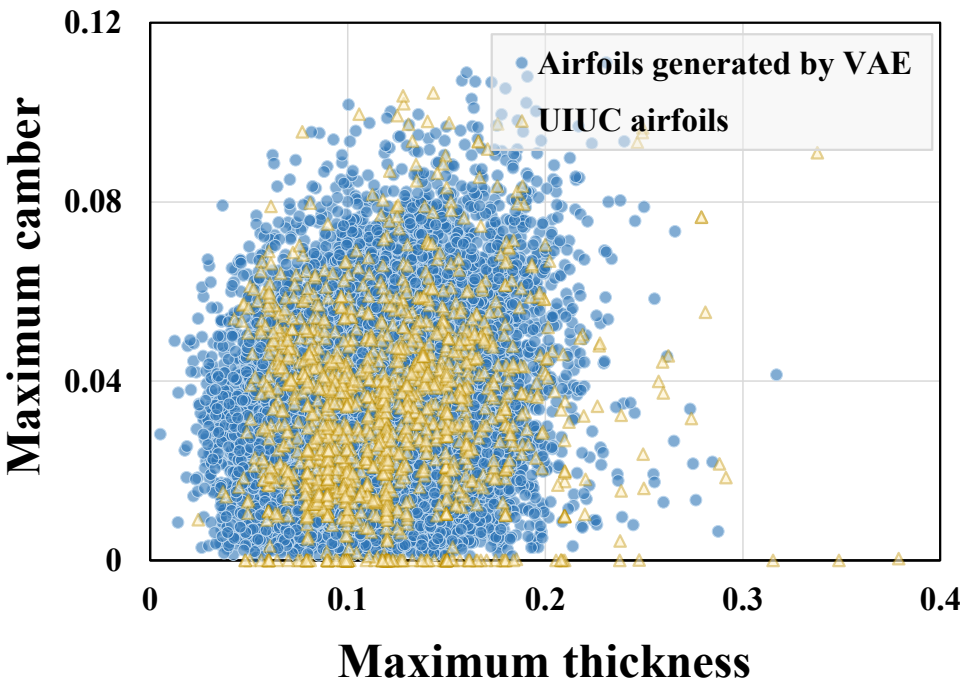

(a) Geometric feature distribution

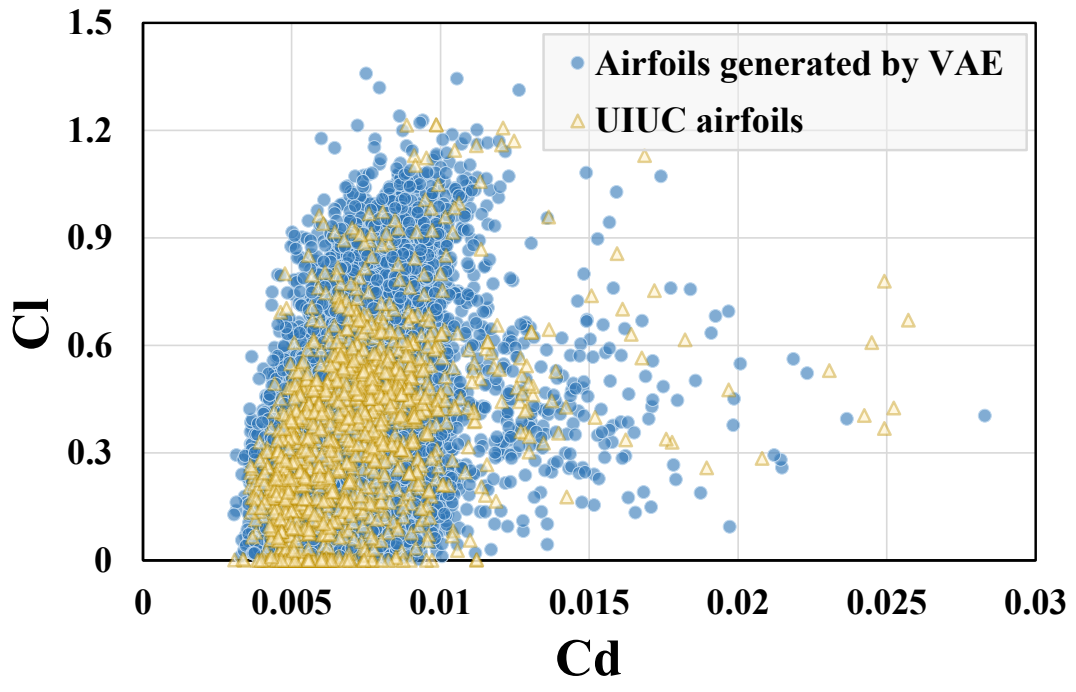

(b) Aerodynamic distribution

Fig. 2 Comparison of the UIUC airfoil database and airfoils generated by VAE

### *3.1.1 Airfoil lift-to-drag ratio conditional generative*

The conditional generation capability of SSCVAE is evaluated using a single aerodynamic performance label. A labeled dataset $\boldsymbol{\mathcal{D}}_{\boldsymbol{L}}$ containing 2000 airfoil geometries and their corresponding lift-to-drag ratios is constructed. Unlabeled datasets $\boldsymbol{\mathcal{D}}_{\boldsymbol{U}}$ containing 2000, 6000, and 10000 airfoils are constructed, respectively. All labeled data are used for model training. The probability density distribution of the $L/D$ values is shown in Fig. 3, with most samples concentrated within $L/D \in (0, 160)$. To evaluate conditional generation and extrapolation capabilities of the model, 300 labels are randomly sampled from $L/D \in (0, 200)$ as generation conditions. The actual $L/D$ values of the generated airfoils, denoted by $L/D^{gen}$, are evaluated using XFOIL, and the deviations from the target values are calculated.

Table 1 compares the conditional generation error with different numbers of unlabeled samples. Compared with CVAE, SSCVAE achieves lower conditional generation errors in all tests after incorporating unlabeled data. The MAE and RMSE are reduced by 18.0%–27.4% and 22.4%–26.8%, respectively. The hyperparameters of SSCVAE are selected from the predefined candidate values for each setting. The value of $\alpha_{sup}$ decreases as the number of unlabeled samples increases. As shown in Eq. (21), a smaller $\alpha_{sup}$ reduces the relative contribution of the supervised loss to the overall objective. As the number of unlabeled samples increases, the influence of $\mathcal{L}_U$ increases. Accordingly, $\alpha_{sup}$ decreases to balance the contributions of the objective terms. SSCVAE w/o Masking denotes the ablation model without the label masking mechanism. After hyperparameter optimization, its generation accuracy remains slightly lower than that of the SSCVAE, demonstrating the effectiveness of the label masking mechanism.

The generation accuracy of SSCVAE (blue circles) and CVAE (yellow diamonds) with 6000 unlabeled samples is shown in Fig. 4. The horizontal axis represents the target condition, while the vertical axis represents the actual aerodynamic performance. Compared with CVAE, the SSCVAE results are closer to the ideal reference line, indicating higher conditional generation accuracy. For this relatively simple task, both models retain conditional generation capability for conditions near and beyond the training data distribution, but their generation errors increase in these regions.

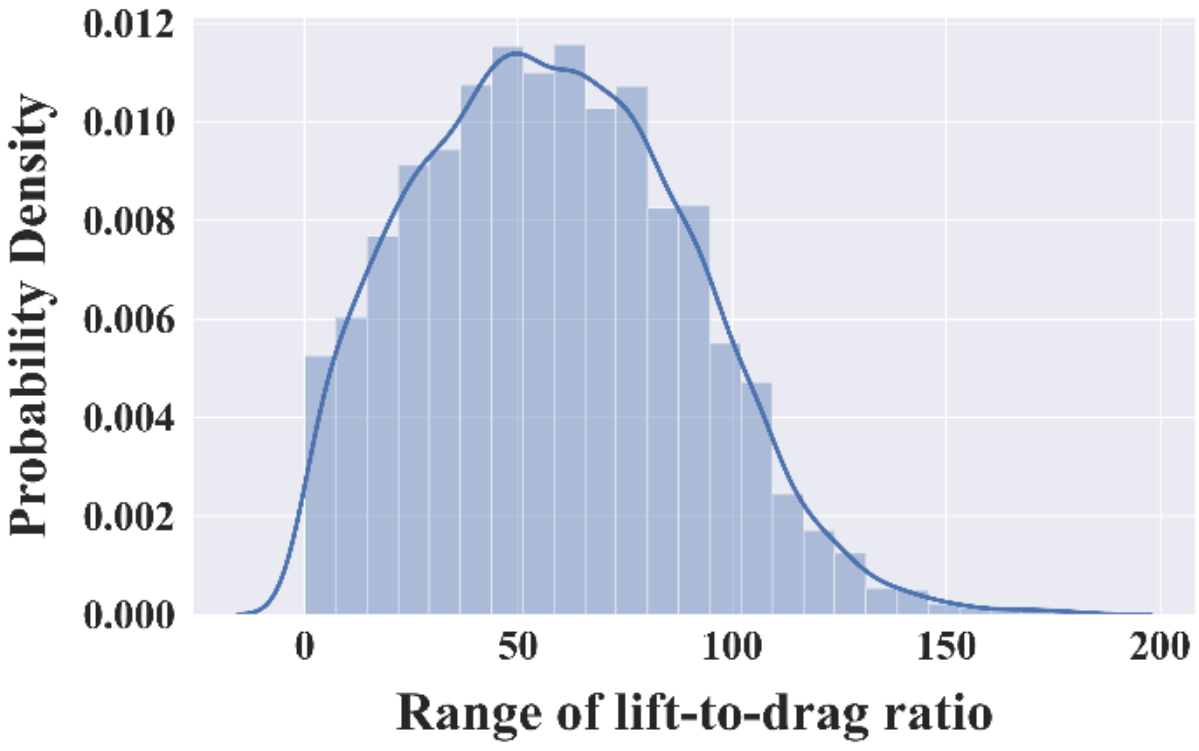

Fig. 3 Lift-to-drag ratio distribution of the XFOIL dataset

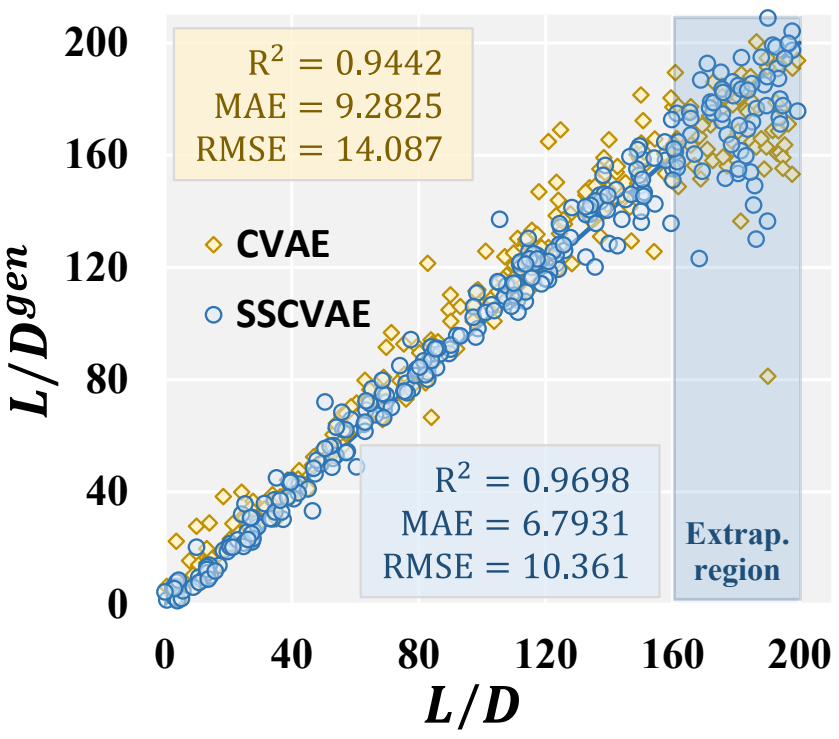

Fig. 4 Comparison of conditional generation errors

Table 1 Comparison of CVAE and SSCVAE generation results under randomly sampled conditions within $L/D \in (0,200)$

| Model | Labeled samples | Unlabeled samples | $\alpha_{pri}$ | $\alpha_{sup}$ | $R^2 \uparrow$ | MAE ↓ | RMSE ↓ |
|---|---|---|---|---|---|---|---|
| CVAE | 2000 | - | - | - | 0.944 | 9.283 | 14.09 |
| | | 2000 | 0 | 0.5 | 0.966 | 7.612(-18.0%) | 10.928(-22.4%) |
| SSCVAE | 2000 | 6000 | 0 | 0.4 | **0.970** | **6.739(-27.4%)** | 10.361(-26.4%) |
| | | 10000 | 0 | 0.3 | **0.970** | 7.232(-22.1%) | **10.316(-26.8%**) |
| SSCVAE w/o Masking | 2000 | 6000 | $10^{-5}$ | 0.4 | 0.963 | 6.926 | 11.382 |

A quantitative analysis of SSCVAE with different numbers of unlabeled samples is shown in Fig. 5. When no unlabeled samples are used, the model degenerates to CVAE. The conditional generation and reconstruction errors show similar trends. Under all settings, SSCVAE achieves lower reconstruction errors than CVAE. As the number of unlabeled samples increases, the reconstruction error first decreases and then increases. The initial reduction indicates that an appropriate amount of unlabeled data helps the model better learn the geometric distribution of airfoils. This also contributes to improved conditional generation accuracy. However, when the amount of unlabeled data increases further, the pseudo-label errors may be amplified, thereby weakening the model performance. Figure 6 compares the eight samples with the largest reconstruction errors in CVAE and SSCVAE trained with 6000 unlabeled samples. The SSCVAE reconstructions are closer to the original airfoil geometries, demonstrating more robust reconstruction performance for challenging samples.

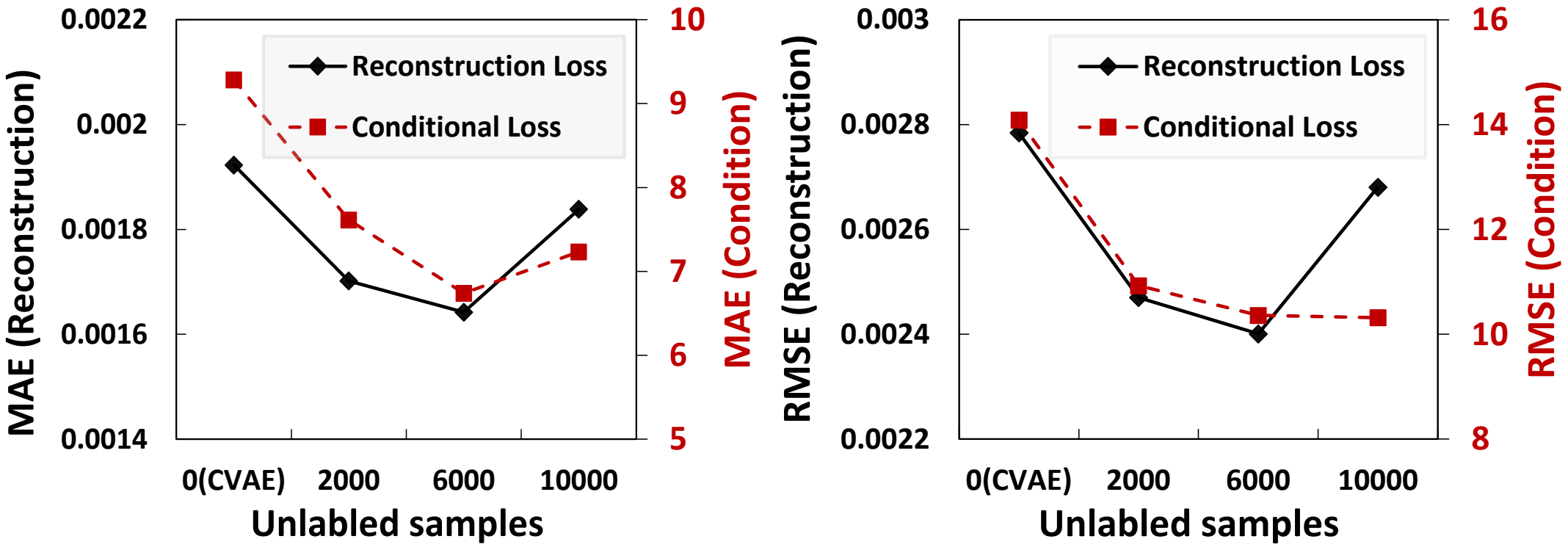

Fig. 5 Variation of sample reconstruction and conditional generation errors with the number of unlabeled samples

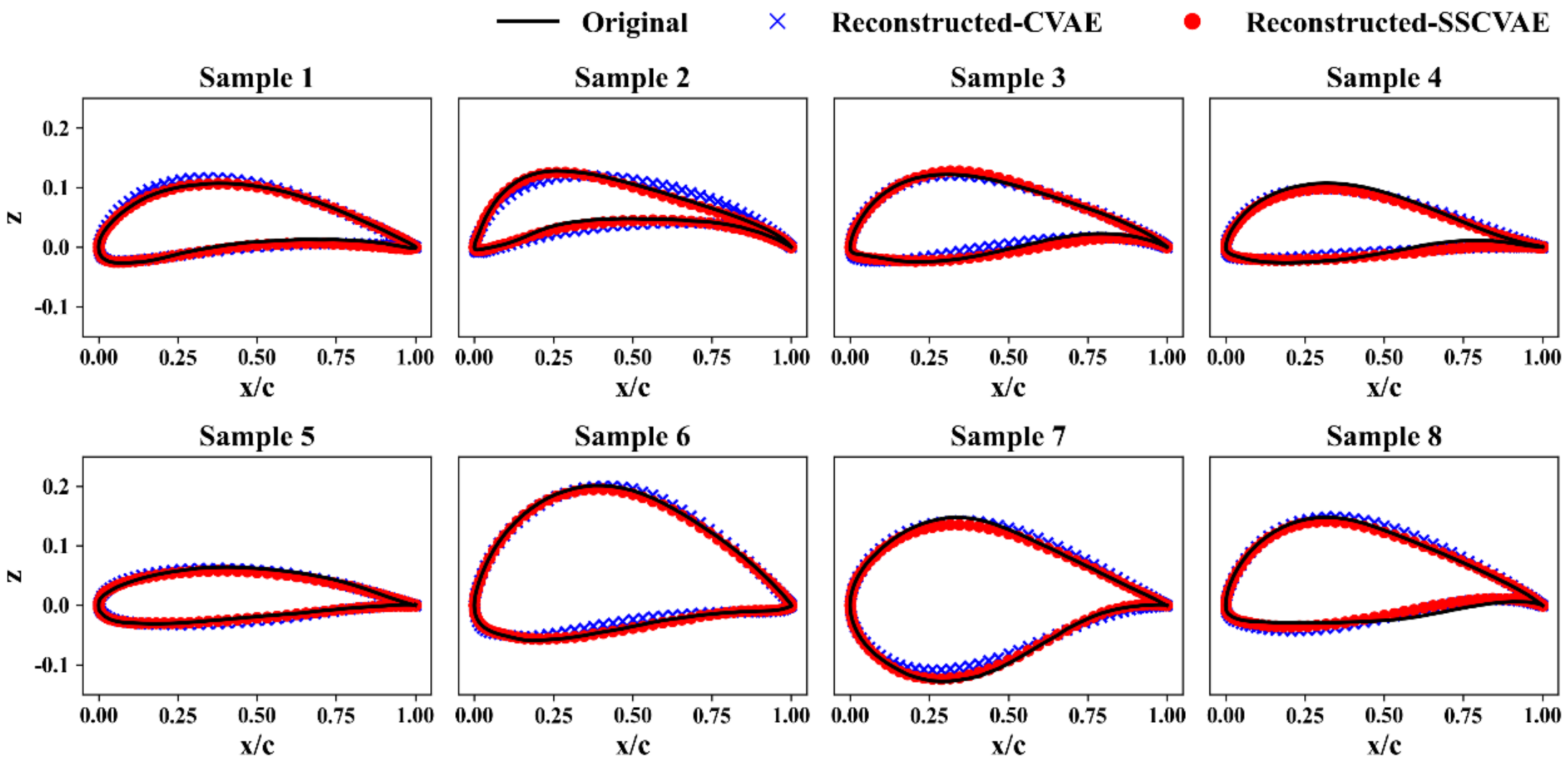

Fig. 6 Comparison of the eight samples with the largest reconstruction errors between SSCVAE and CVAE

Furthermore, conditional generation accuracy and geometric diversity are compared between CVAE and SSCVAE under two fixed conditions. To ensure a meaningful comparison of geometric diversity, $D_{\mathrm{geo}}$ is calculated only for samples whose relative error with respect to the XFOIL results is below 1%. The two conditions are $L/D = 90$ and $L/D = 140$, respectively. The corresponding $L/D^{gen}$ values are obtained using XFOIL. For each condition, 100 samples are generated through repeated sampling. The results are summarized in Table 2. Under both conditions, SSCVAE achieves higher generation accuracy while maintaining greater geometric diversity than CVAE. These results demonstrate that the proposed semi-supervised modeling strategy can improve both the generation quality and diversity. The generated samples are ranked according to their generation errors. Four representative samples are selected for visualization: the sample with the smallest error (Best case), the sample near the lower one-third percentile (Lower-middle case), the sample near the upper one-third percentile (Upper-middle case), and the sample with the largest error (Worst case). The results are shown in Fig. 7. Due to the probabilistic nature of generative models and the challenging target conditions, some results may inevitably exhibit large deviations from the target conditions, as observed in the Worst case.

Table 2 Generation error and geometric diversity under fixed conditions. Case 1: $L/D = 90$; Case 2: $L/D = 140$

| Model | Conditions | MAE ↓ | RMSE ↓ | $D_{geo}$ ↑ (within 1% error) |
| --- | --- | --- | --- | --- |
| CVAE | Case 1 | 7.3712 | 10.4993 | 0.1623 |
| | Case 2 | 10.2511 | 13.0148 | 0.1306 |
| SSCVAE | Case 1 | **4.7239 (-35.9%)** | **6.7368 (-35.8%)** | **0.1736 (+7.0%)** |
| | Case 2 | **8.6080 (-16.0%)** | **12.0978 (-7.0%)** | **0.1333 (+2.1%)** |

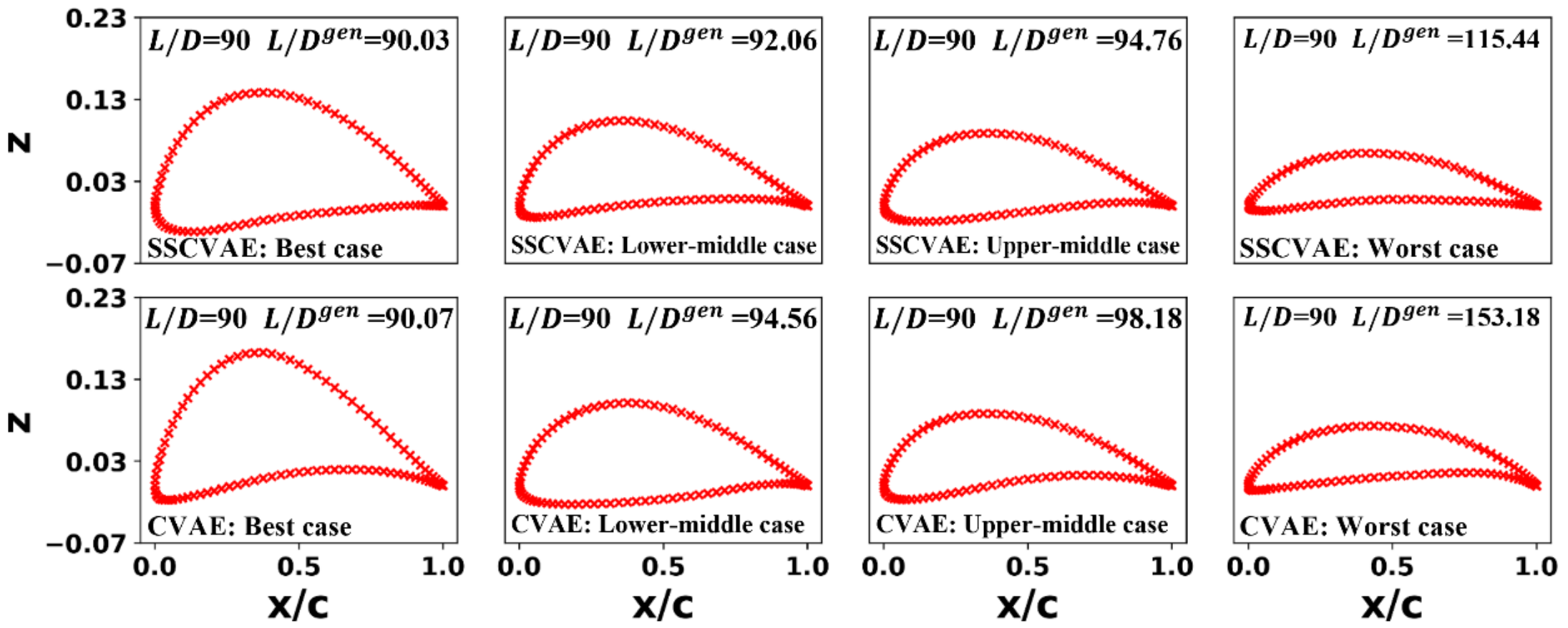

(a) Case 1

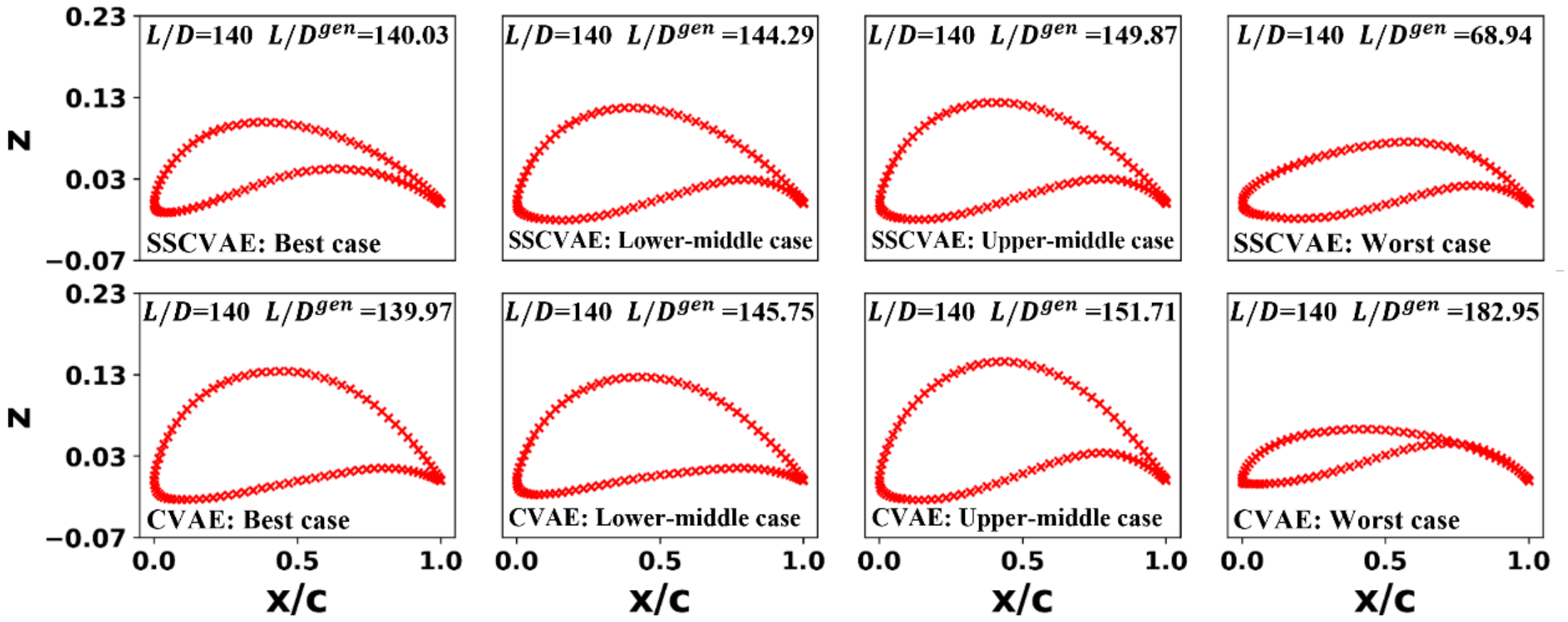

(b) Case 2

Fig. 7 Generated results under different error levels

### *3.1.2 Airfoil lift-to-drag ratio conditional generative under area constraint*

In practical airfoil design, geometric constraints, such as area, are often required [39,40].

Therefore, we consider both the $L/D$ and area ($Area$) as conditional variables. The test is conducted using the dataset described in Section 3.1.1. The area is calculated by integrating the airfoil geometry. A total of 300 condition pairs are randomly sampled within $L/D \in (0,140)$ and $Area \in (0.12,0.15)$ to evaluate the conditional generation capability. The generation errors of SSCVAE and CVAE are compared in Table 3. Compared with CVAE, SSCVAE generates airfoils that better satisfy both the aerodynamic performance and area constraints. This indicates that incorporating unlabeled data helps improve the consistency of the generated geometries with the specified conditions.

Table 3 Comparison of generation errors under lift-to-drag ratio and area conditions

| Model | Labeled samples | Unlabeled samples | $\alpha_{pri}$ | $\alpha_{sup}$ | MAE ↓ | | RMSE ↓ | |
|---|---|---|---|---|---|---|---|---|
| | | | | | $L/D$ | $Area$ $(\times 10^{-3})$ | $L/D$ | $Area$ $(\times 10^{-3})$ |
| CVAE | 2000 | - | - | - | 7.416 | 2.142 | 10.217 | 2.824 |
| SSCVAE | 2000 | 2000 | $10^{-5}$ | 0.4 | **7.228** | **1.345** | **9.563** | **1.780** |
| | | 10000 | $10^{-2}$ | 0.2 | **6.734** | **1.726** | **8.768** | **2.273** |

Table 4 compares the conditional generation performance of CVAE and SSCVAE trained with 2000 unlabeled samples under two fixed conditions. For each condition, 100 samples are generated through repeated sampling. Case 1 is $L/D = 90, Area = 0.14$, and Case 2 is $L/D = 140, Area = 0.10$. The geometric diversity is calculated from samples whose relative errors in both aerodynamic performance and area are below 1%. These results demonstrate the effectiveness of SSCVAE for constrained geometric generation, and show that incorporating unlabeled data can improve both generation accuracy and diversity.

Table 4 Generation error and geometric diversity under fixed conditions. Case 1: $L/D = 90, Area = 0.14$; Case 2: $L/D = 140, Area = 0.10$

| Model | Conditions | MAE ↓ | | RMSE ↓ | | $D_{geo}$ ↑ (within 1% error) |
|---|---|---|---|---|---|---|
| | | $L/D$ | $A$ $(\times 10^{-3})$ | $L/D$ | $A$ $(\times 10^{-3})$ | |
| CVAE | Case 1 | 4.3623 | 1.3497 | 5.2630 | 1.7759 | 0.0943 |
| | Case 2 | 6.3706 | 3.5050 | 7.4361 | 4.2928 | 0.0918 |
| SSCVAE | Case 1 | **3.1983 (-26.7%)** | **0.9196 (-31.9%)** | **3.8902 (-26.1%)** | **1.2263 (-30.9%)** | **0.1031 (+9.3%)** |
| | Case 2 | **3.2893 (-48.4%)** | **1.2961 (-63.0%)** | **4.5363 (-39.0%)** | **1.6912 (-60.6%)** | **0.0942 (+2.6%)** |

### *3.2 RANS-based airfoil aerodynamic generation considering flow conditions*

This section further evaluates the proposed model using the UniFoil dataset [41]. UniFoil is a general airfoil database constructed using RANS simulations. It contains various airfoil geometries and their aerodynamic properties, including lift and drag coefficients, covering a wide range of Reynolds numbers $Re$, Mach numbers $Ma$, and angles of attack $\alpha$. A subset of the fully turbulent (FT) dataset under subsonic flow is selected, covering flow conditions of $Re \in (10^6, 10^7)$, $Ma \in (0.2,0.7)$, $\alpha \in (0^\circ, 5^\circ)$. After removing aerodynamic outliers, a labeled dataset containing 20000 samples and 3700 distinct airfoils is constructed for model training. Each airfoil is represented by 281 discrete coordinate points at the same chordwise locations. The $L/D$ distribution of the dataset is shown in Fig. 8, with most samples falling within $L/D \in (0, 110)$. The airfoil coordinates are used as the geometric input to ensure the generality of geometric representation. In addition to $L/D$, $Re$, $Ma$, and $\alpha$ are introduced as condition variables for shape generation to account for different flow conditions.

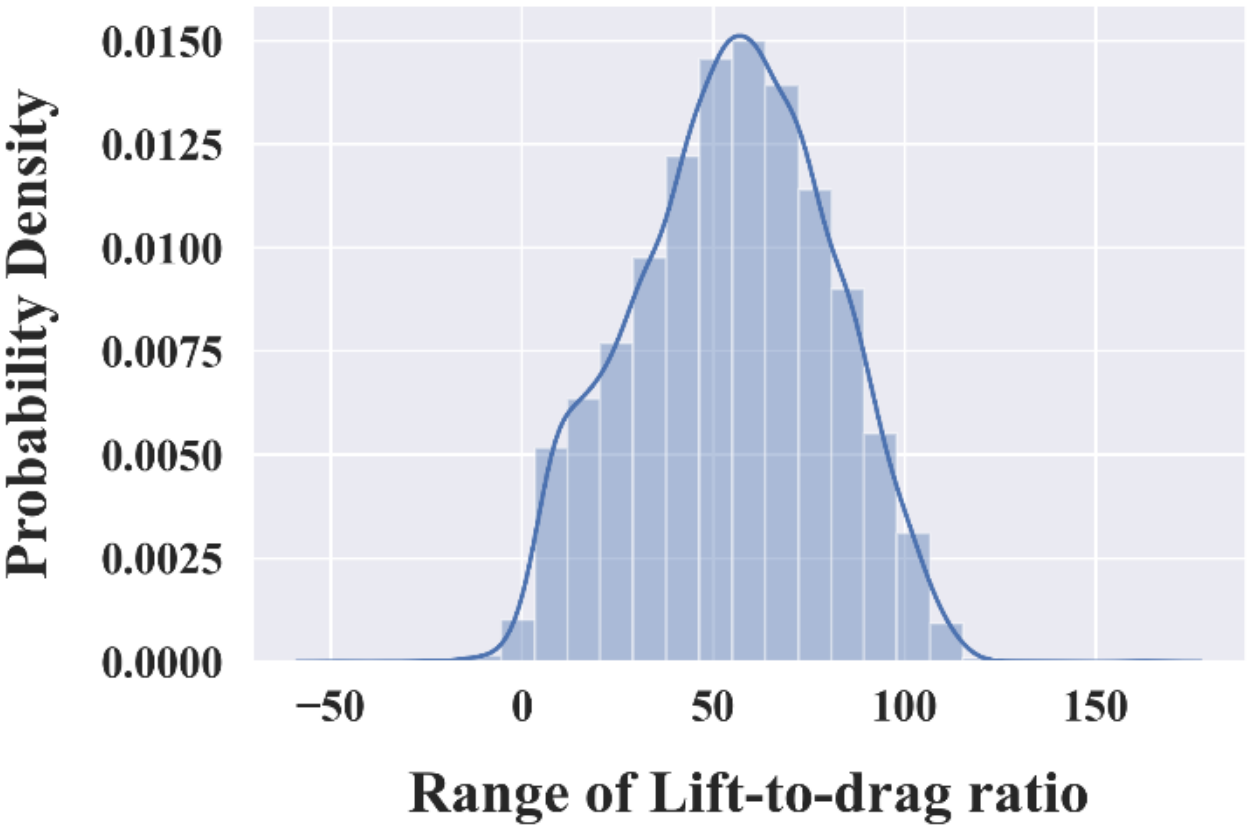

Fig. 8 Lift-to-drag ratio distribution of a subset of the UniFoil dataset

We reproduce the numerical simulation procedure used in UniFoil to evaluate the conditional generation accuracy of the model. The generated airfoils are meshed using pyHyp [42] to generate structured grids. The high-fidelity aerodynamic performance is computed using the ADflow [43] solver. The errors between the computational fluid dynamics (CFD) results and the target conditions are used to evaluate the generation accuracy of the model. Airfoil geometry is randomly selected from the dataset to compare the consistency between the numerical simulation procedure in this work and the results reported in UniFoil. As shown in Fig. 9, the relative error in the lift coefficient computed in this work is approximately 0.15% compared with the original data, while the drag coefficients are nearly identical. These results demonstrate good consistency between our results and the open-source dataset.

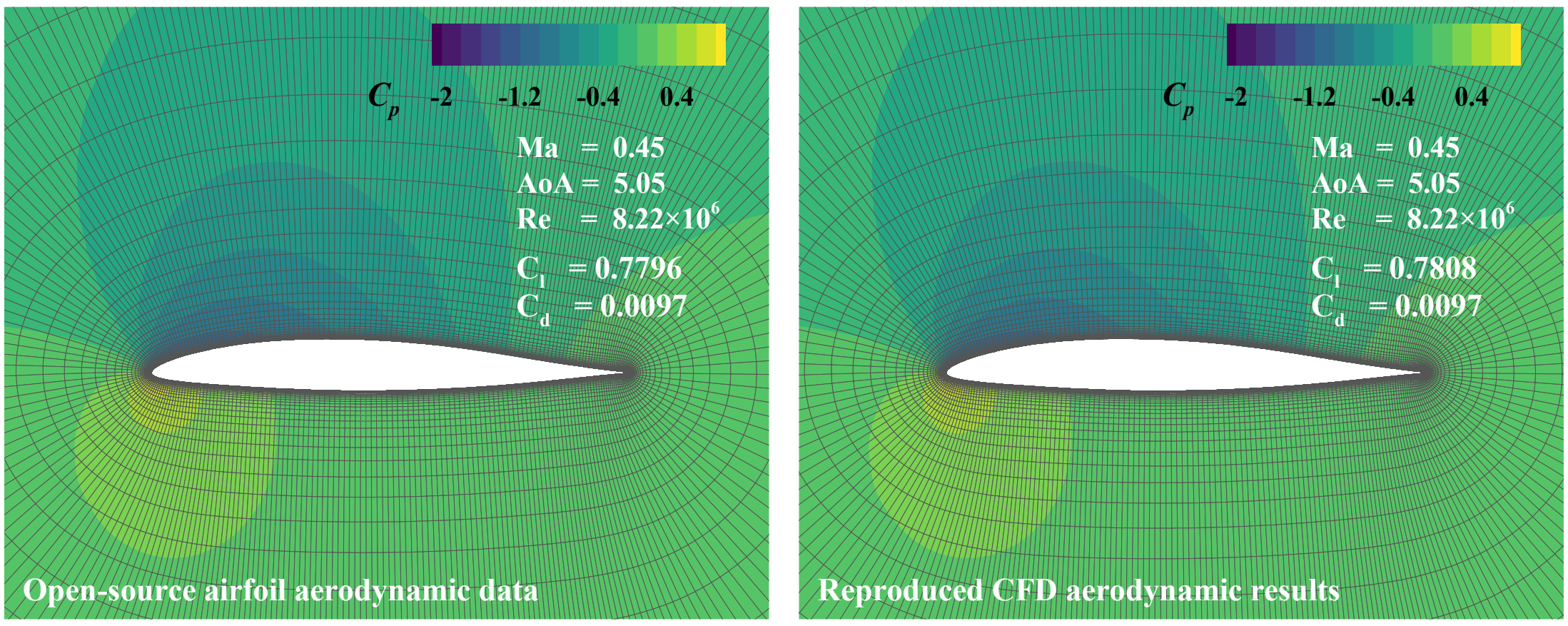

Fig. 9 Validation of the reproduced numerical simulation results against open-source aerodynamic data.

To evaluate the conditional generation capabilities of the models under various combinations of aerodynamic performance and flow conditions, 100 generation conditions are constructed by randomly combining $L/D \in (40, 100)$ with freestream parameters sampled within the range of the UniFoil dataset. The proposed SSCVAE is compared with CVAE, $\mathcal{S}$-CVAE [18], cWGAN [33], cWGAN-gp [34,35]. For SSCVAE, $\alpha_{pri} = 10^{-5}$, $\alpha_{sup} = 0.5$, and the ratio of labeled to unlabeled airfoils is 1:2. All airfoils are obtained from the UniFoil dataset. The $L/D^{gen}$ values of the generated airfoils are obtained through CFD simulations under the corresponding flow conditions. The generation results are compared in Table 5. SSCVAE achieves the best conditional generation accuracy among all the models for this task. However, the generation errors of all models are relatively large, and the overall $R^2$ values are low, with CVAE even producing negative values. This is mainly because the aerodynamic performance and freestream conditions are randomly sampled, resulting in some condition combinations that are difficult to cover with the training data or potentially unreasonable. CVAE is affected most significantly by these conditions. For cWGAN and cWGAN-gp, since the airfoil coordinates are directly used as the input and output, these models tend to generate airfoils with non-smooth surfaces in this task [20]. These may lead to failures in mesh generation or numerical simulations.

The generated airfoil geometries, aerodynamic performance, and pressure fields corresponding to different error levels for SSCVAE and CVAE are shown in Fig. 10. The Worst case mainly results from the challenging combinations of generation conditions, such as high Mach number, high angle of attack, and low lift-to-drag ratio, obtained through random sampling. These conditions may be difficult to cover in the training data or may be potentially unreasonable, resulting in large deviations between the generated results and the target conditions. Nevertheless, the generative models still produce seemingly reasonable airfoils, despite their large deviations from the target conditions. Furthermore, 100 conditions are randomly selected from the UniFoil dataset, excluding the training set. This test is used to evaluate the generation capabilities of the models under physically realizable conditions. As shown in Table 6, SSCVAE still achieves the best generation performance. Compared with the challenging generation conditions in Table 5, the generation errors of all models are significantly reduced in this test. However, in practical shape design, users generally cannot determine in advance whether a given combination of aerodynamic performance and flow conditions corresponds to a physically realizable airfoil.

Table 5 Comparison of generation errors under randomly sampled lift-to-drag ratio and flow conditions

| Model | Labeled samples | Unlabeled samples | $R^2 \uparrow$ | $\mathrm{MAE} \downarrow$ | $\mathrm{RMSE} \downarrow$ |
| --- | --- | --- | --- | --- | --- |
| SSCVAE | 20000(3700 airfoils) | 7400 | **0.6483** | **6.3061** | **10.4751** |
| CVAE | 20000 | - | -0.2999 | 10.7527 | 20.1390 |
| $\mathcal{S}$-CVAE | 20000 | - | 0.5259 | 7.2611 | 12.1631 |
| cWGAN | 20000 | - | Insufficient smoothness; unstable mesh generation or CFD analysis | | |
| cWGAN-gp | 20000 | - | 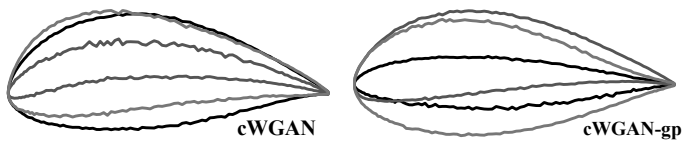 | | |

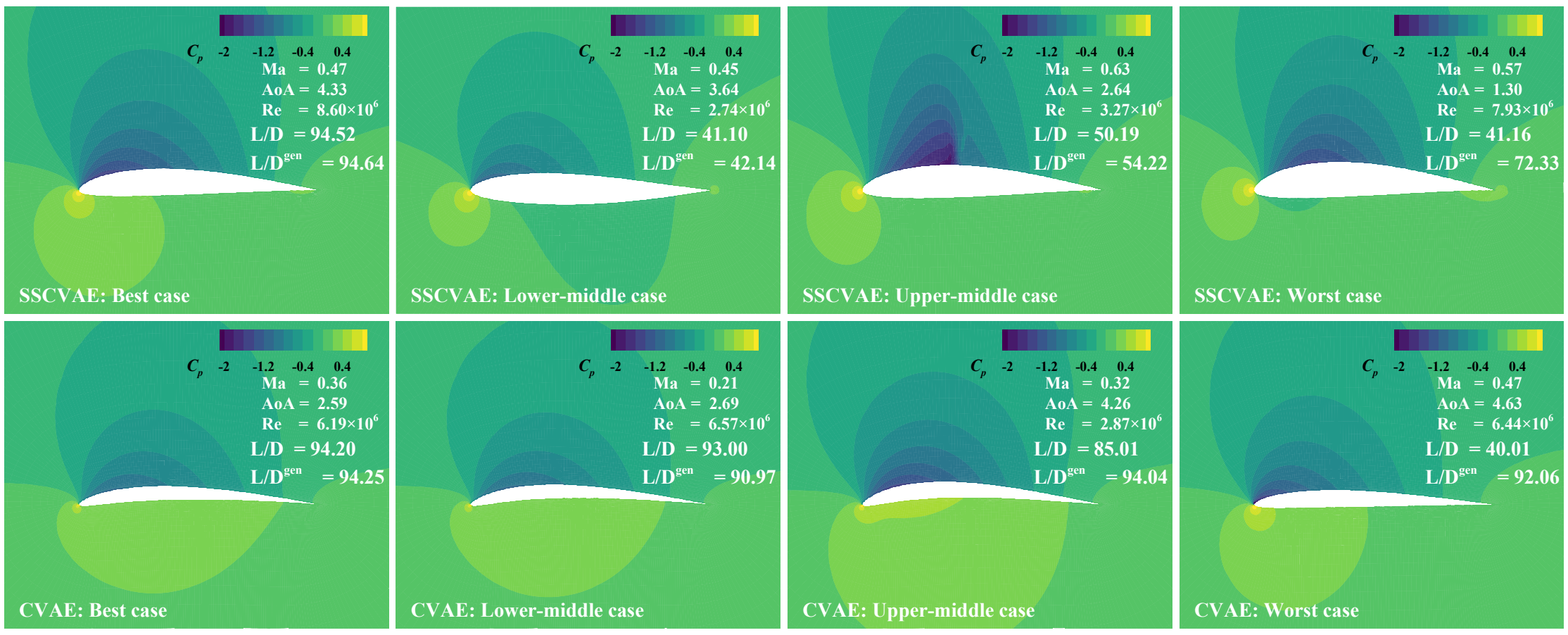

Fig. 10 Comparison of generated airfoil shapes, aerodynamic coefficients, and pressure fields under randomly sampled lift-to-drag ratio and flow conditions

Table 6 Comparison of generation results for 100 additional randomly selected conditions from the dataset

| Model | Labeled samples | Unlabeled samples | $R^2 \uparrow$ | MAE $\downarrow$ | RMSE $\downarrow$ |
| --- | --- | --- | --- | --- | --- |
| SSCVAE | 20000(3700 airfoils) | 7400 | **0.9068** | **4.5922** | **8.9938** |
| CVAE | 20000 | - | 0.8925 | 5.5346 | 9.6563 |
| $\mathcal{S}$-CVAE | 20000 | - | 0.8508 | 6.4292 | 11.3760 |

A fixed target lift-to-drag ratio of $L/D = 70$ is used, and 100 freestream conditions are randomly sampled within the range of the dataset as generation conditions to test the generation capabilities of the models. Fig. 11 shows the distribution of relative errors between the target conditions and the CFD results. The mean, standard deviation (Std), and median of the SSCVAE results (red) are all lower than those of CVAE (blue). SSCVAE has a smaller and more concentrated overall error distribution than CVAE. It can respond more accurately to variations in freestream conditions and generate airfoils that satisfy the target requirements. Fig. 12 shows the generated airfoil geometries and force coefficients corresponding to different error levels for the two models. The generated airfoils exhibit clear variations in geometric features such as thickness and camber to adapt to different freestream conditions. The error between the target $L/D$ and $L/D^{gen}$ is smaller for SSCVAE than for CVAE. For the Worst case, both models exhibit relatively large errors, mainly because the random sampling of flow conditions may result in challenging or extrapolated combinations of generation conditions.

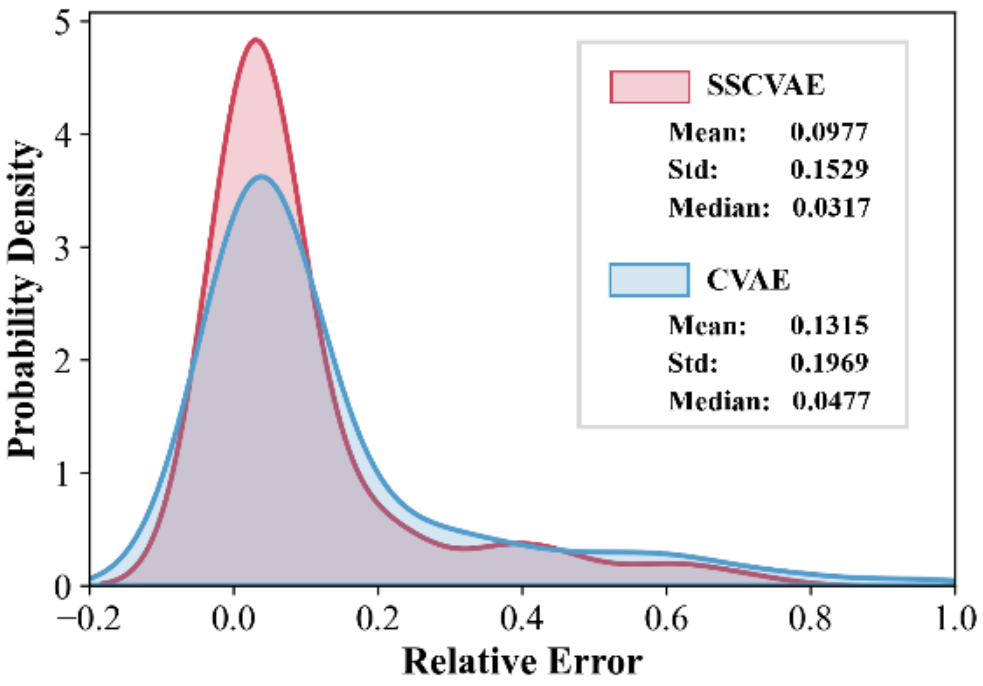

Fig. 11 Comparison of relative error distributions of generated results under $L/D = 70$ and randomly sampled flow conditions

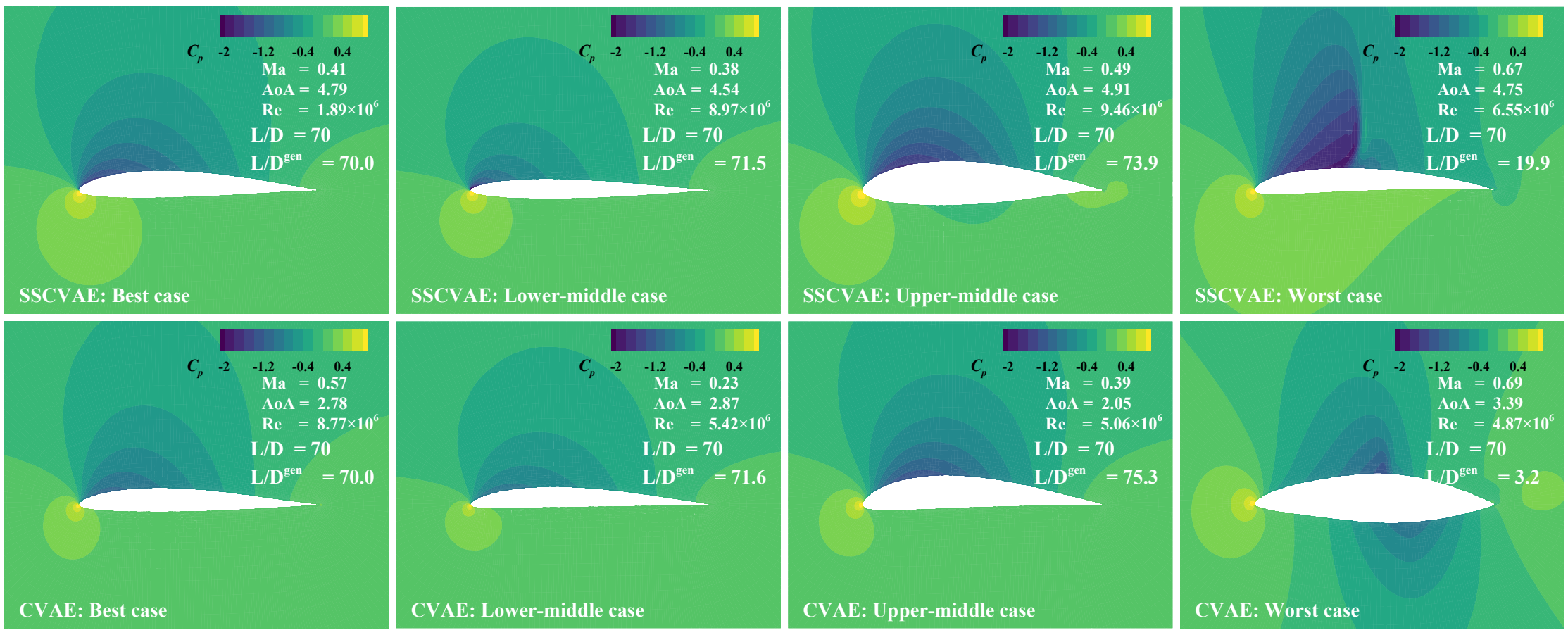

Fig. 12 Comparison of generated airfoil shapes, aerodynamic coefficients, and pressure fields under $L/D = 70$ and randomly sampled flow conditions

Case 1: $L/D = 80, Re = 6.5 \times 10^6, Ma = 0.6, AoA = 4$ and Case 2: $L/D = 100, Re = 6.5 \times 10^6, Ma = 0.6, AoA = 4$ are selected to compare the generation performance, with 100 samples generated for each condition. The error distributions of the conditional generation results are shown in Fig. 13. SSCVAE exhibits lower errors and a more concentrated error distribution than CVAE, indicating higher conditional generation accuracy and stability. For the more challenging Case 2, the conditional generation error of CVAE increases significantly. SSCVAE still maintains high generation accuracy, demonstrating the advantage of incorporating unlabeled airfoil samples. The generated airfoil shapes, aerodynamic coefficients, and pressure fields corresponding to different error levels are shown in Fig. 14. The generated results exhibit variations in thickness, camber, and flow-field characteristics. For repeated generation under fixed conditions, large errors may still occur in the Worst case. This is mainly due to the challenging generation conditions and the inherent randomness of probabilistic generative models, which makes it difficult to avoid this problem.

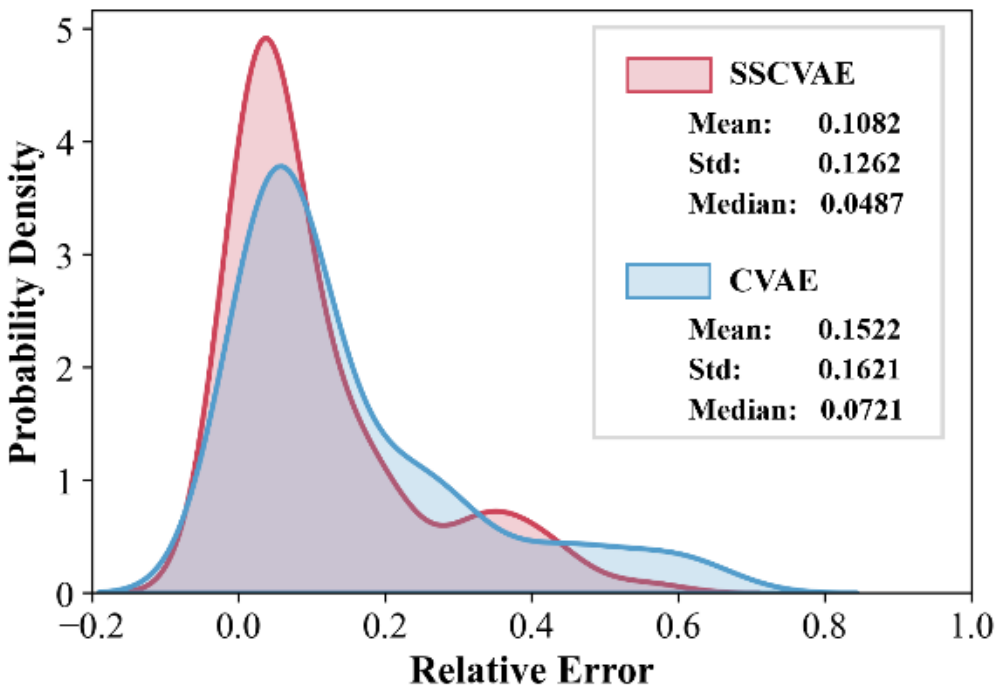

(a) Case 1: $L/D = 80$
$Re = 6.5 \times 10^6, Ma = 0.6, AoA = 4$

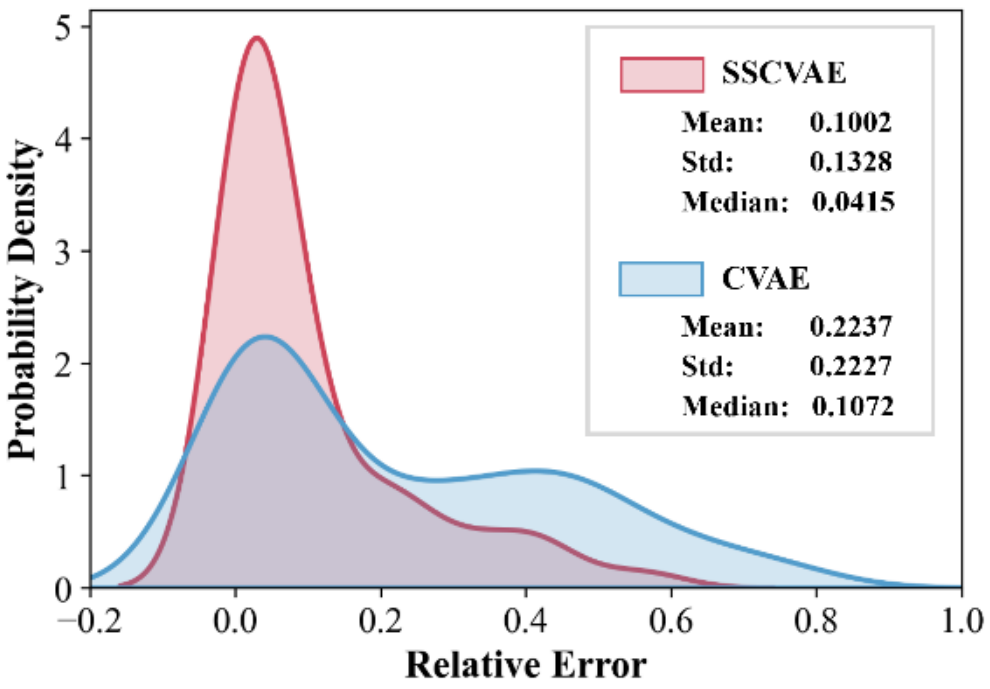

(b) Case 2: $L/D = 100$
$Re = 6.5 \times 10^6, Ma = 0.6, AoA = 4$

Fig. 13 Comparison of error distributions for generated results under fixed conditions

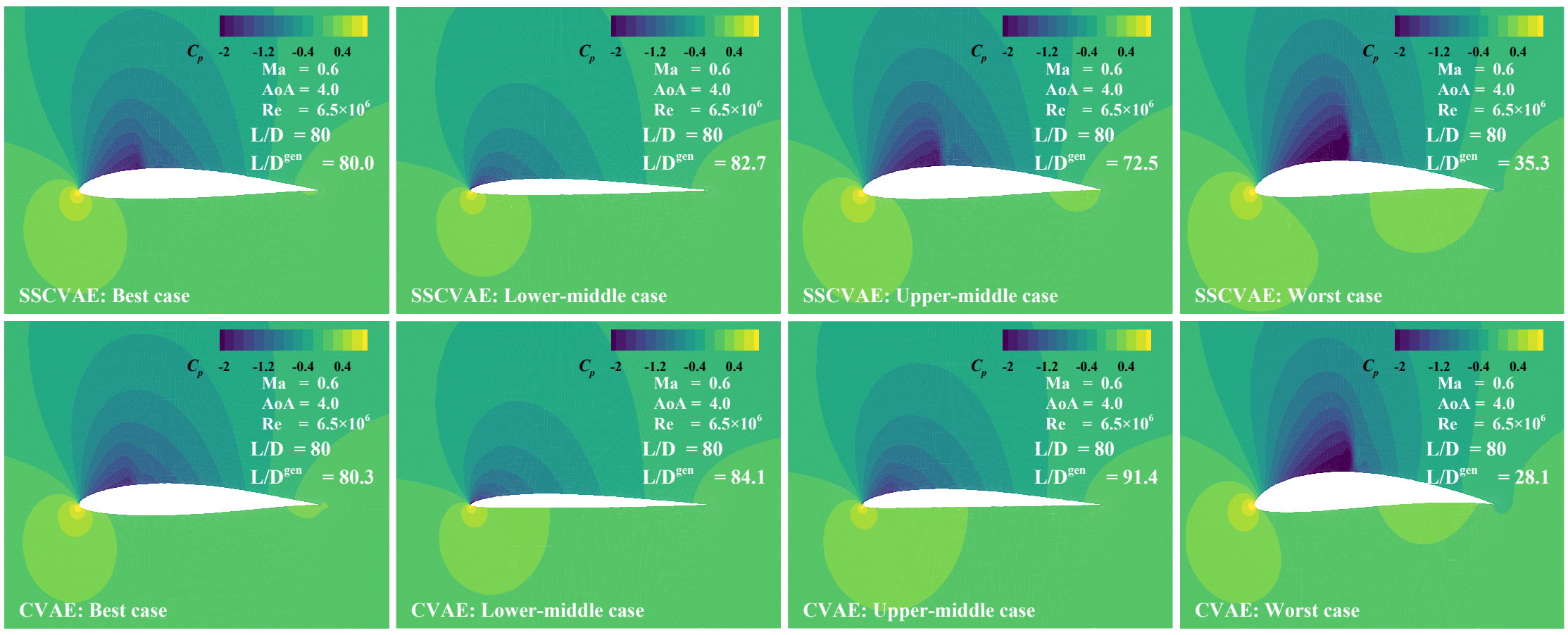

(a) Case 1: $L/D = 80, Re = 6.5 \times 10^6, Ma = 0.6, AoA = 4$

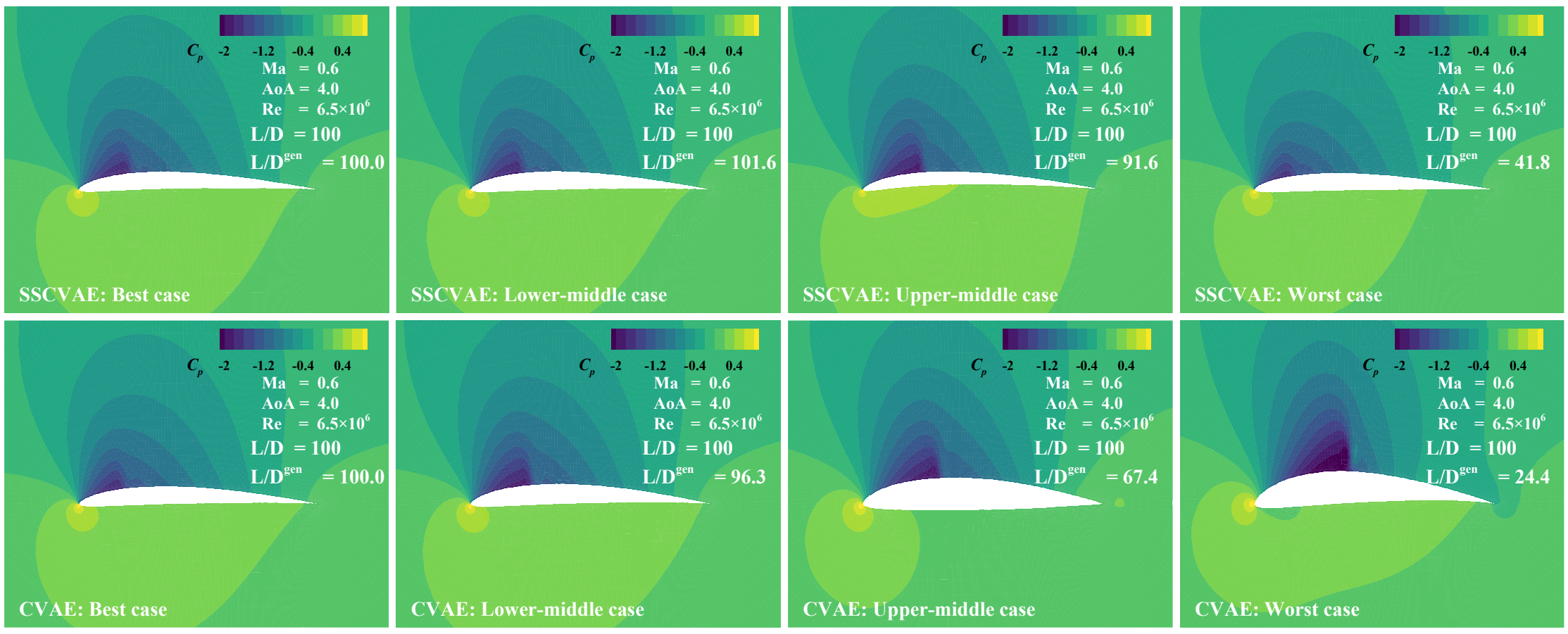

(b) Case 2: $L/D = 100, Re = 6.5 \times 10^6, Ma = 0.6, AoA = 4$

Fig. 14 Comparison of generated airfoil shapes, aerodynamic coefficients, and pressure fields under fixed conditions

Table 7 compares the generation errors and geometric diversity of different models under fixed conditions. Considering the complexity of the problem, $D_{geo}$ is evaluated only for samples with a relative error of less than 5% between the generated conditions and the CFD results. The results show that SSCVAE can achieve a balance between generation accuracy and geometric diversity. For the relatively simple Case 1, SSCVAE shows clear advantages in both generation accuracy and geometric diversity. For the more challenging Case 2, SSCVAE still maintains a clear advantage in generation accuracy, while its geometric diversity remains comparable to that of CVAE. This may be attributed to the more constrained design space under challenging conditions. CVAE exhibits relatively poor conditional generation accuracy, especially under the more challenging conditions of Case 2. $\mathcal{S}$-CVAE shows potential in conditional generation accuracy, but its $D_{geo}$ value (geometric diversity) is significantly lower than that of CVAE and SSCVAE. Fig. 15 shows the geometric diversity of the airfoils generated by different methods under Case 1. SSCVAE produces more diverse geometries, with more varied camber distributions on the lower surfaces, whereas the generated airfoils from $\mathcal{S}$-CVAE show an obvious convergence tendency.

Table 7 Generation error and geometric diversity under fixed conditions. Case1: $L/D = 80, Re = 6.5 \times 10^6, Ma = 0.6, AoA = 4$; Case 2: $L/D = 100, Re = 6.5 \times 10^6, Ma = 0.6, AoA = 4$;

| Model | Conditions | MAE ↓ | RMSE ↓ | $D_{geo}$ ↑ (within 5% error) |
|---|---|---|---|---|
| CVAE | Case 1 | 12.1731 (Base) | 17.7890 (Base) | 0.1714 (Base) |
| | Case 2 | 22.3703 (Base) | 31.5663 (Base) | 0.0952 (Base) |
| $\mathcal{S}$-CVAE | Case 1 | 10.4069 | 13.0948 | 0.1348 |
| | Case 2 | 8.2918 | 15.3265 | 0.0681 |
| SSCVAE | Case 1 | 8.6571 (-28.8%) | 13.2977 (-25.2%) | 0.2231 (+30.2%) |
| | Case 2 | 10.0190 (-55.2%) | 16.6317 (-47.3%) | 0.0927 (-2.6%) |

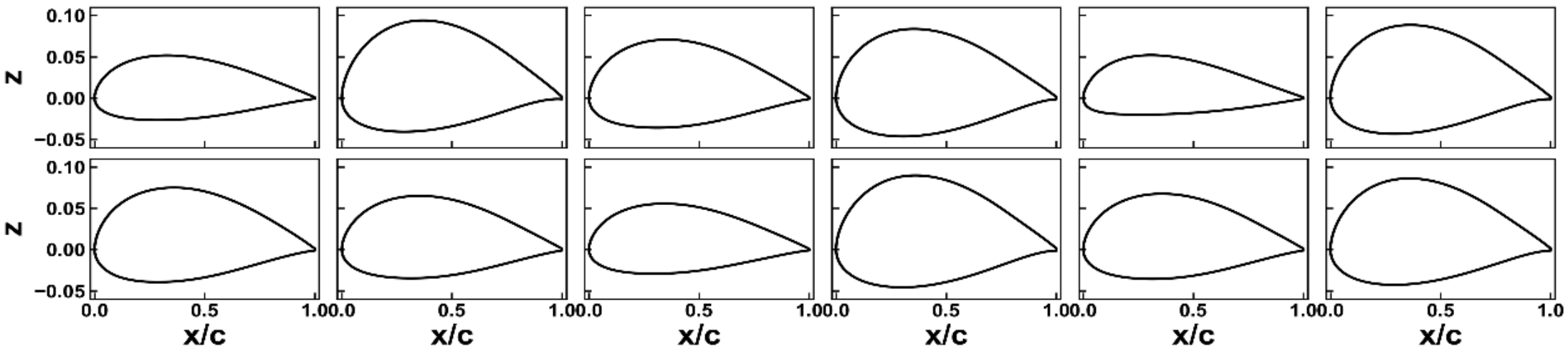

(a) CVAE

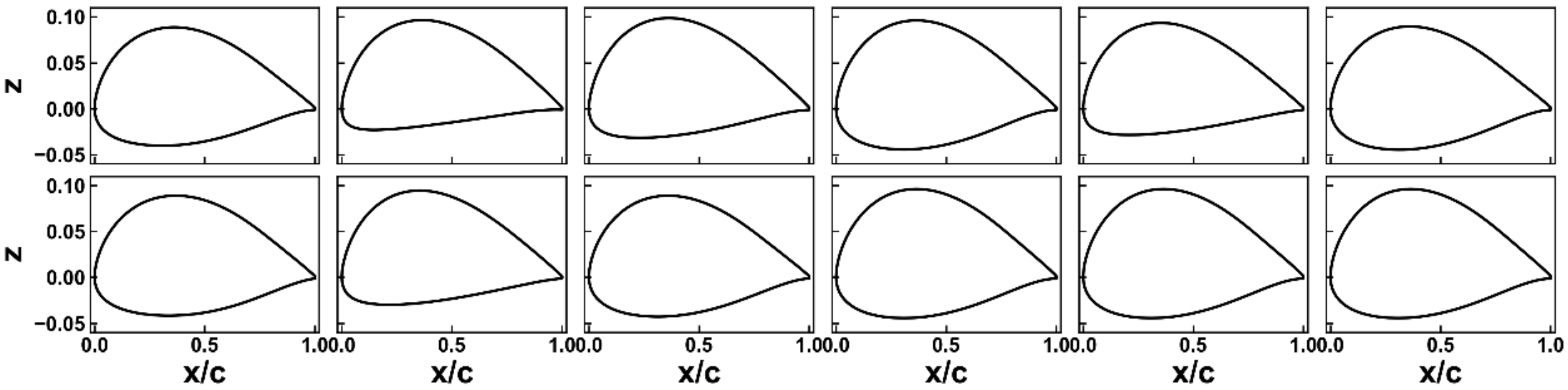

(b) $\mathcal{S}$-CVAE

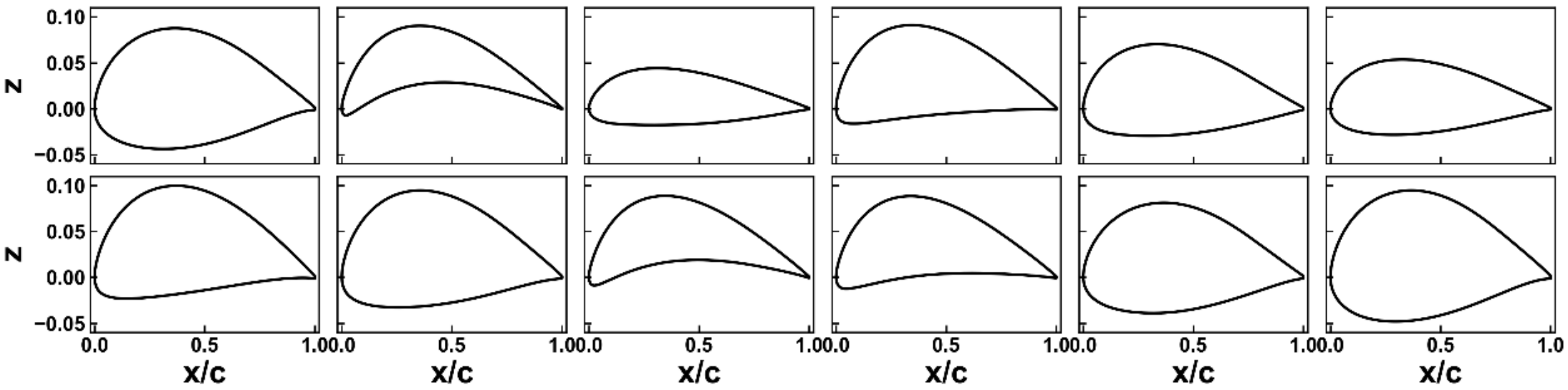

(c) SSCVAE

Fig. 15 Geometric diversity of the generated shapes for Case 1

## 4. Conclusion

This study explores the potential of semi-supervised learning in generative aerodynamic design. We propose a SSCVAE model for accurate and diverse generative aerodynamic shape design. Unlike conventional methods that rely solely on labeled data, the proposed approach jointly exploits limited labeled data and abundant unlabeled geometric data to learn richer geometric information. In terms of model architecture, labeled data are used to learn the label distribution, while a label-masking mechanism is introduced to further exploit their geometric information. A probabilistic label inference network with statistical prior constraints is constructed to accommodate complex continuous design conditions. Unlabeled data are assigned pseudo-labels through this network and incorporated into variational inference to enrich geometric feature learning.

The results of the XFOIL-based airfoil aerodynamic generation case demonstrate that incorporating unlabeled geometric data helps improve the accuracy and diversity of conditional generation. With an appropriate amount of unlabeled data, the model achieves lower geometric reconstruction errors than the model trained using labeled data alone. This indicates that unlabeled data helps the model learn a more comprehensive representation of aerodynamic shape distributions. However, as the number of unlabeled samples increases, both geometric reconstruction errors and conditional generation errors first decrease and then increase. This suggests that while an appropriate amount of unlabeled data can enrich the learned geometric distribution, excessive unlabeled data may lead to the accumulation of pseudo-labeling errors, negatively affecting model performance.

Further tests are conducted on the RANS-based airfoil aerodynamic generation case considering flow conditions. The results show that the proposed method also outperforms existing state-of-the-art conditional generative methods in terms of generation accuracy and diversity. These results demonstrate the greater practical value of the proposed method, which can accurately generate diverse designs to accommodate different potential requirements. In future work, we aim to further explore the potential of the proposed method using three-dimensional aerodynamic shape datasets. We can also explore more effective strategies, such as transfer learning, to exploit geometric information from unlabeled data for conditional generative modeling.

## Acknowledgments

This study was supported by the National Natural Science Foundation of China (Grant No.U2441211), and Natural Science Basic Research Program of Shaanxi

Province (Grant 2025JC-YBMS-043).